%% file: paper.tex
\PassOptionsToPackage{dvipsnames}{xcolor}
\PassOptionsToPackage{oneside}{geometry}
\documentclass[twocolumn]{aastex702}
\received{\today}
\shorttitle{\gaia BH15 as a proto-Milky Way black hole}
\shortauthors{Wagg \& Horta et al.}
\graphicspath{{figures/}}

\usepackage{lipsum}
\usepackage{physics}
\usepackage{multirow, makecell}
\usepackage{xspace}
\usepackage{natbib}
\usepackage{fontawesome5}
\usepackage{wrapfig}
\usepackage[figuresright]{rotating}
\usepackage{subcaption}
\usepackage{booktabs}
\usepackage{siunitx}

\usepackage{graphicx}
\usepackage{xcolor}
\usepackage{comment}
\usepackage{etoolbox}

\newcommand{\version}{publicAPW}

\makeatletter
\NewCommandCopy{\ver@includegraphics}{\includegraphics}
\let\ver@floatreset\@floatboxreset
\newcommand{\ver@legend}{}

\newcommand{\usevercolor}[1]{%
  \color{ver#1}%
  \def\@floatboxreset{\ver@floatreset\color{ver#1}}%
  \renewcommand{\includegraphics}[2][]{%
    {\setlength{\fboxsep}{0pt}\setlength{\fboxrule}{1.5pt}%
     \fcolorbox{ver#1}{white}{\ver@includegraphics[##1]{##2}}}}%
}

\newcommand{\defineversion}[2]{%
  \colorlet{ver#1}{#2}%
  \appto\ver@legend{\quad\textcolor{ver#1}{#1}}%
  \ifdefstring{\version}{ALL}{%
    \specialcomment{#1}{\begingroup\usevercolor{#1}}{\endgroup}%
    \expandafter\newcommand\csname only#1\endcsname[1]{{\usevercolor{#1}##1}}%
  }{\ifdefstring{\version}{#1}{%
    \includecomment{#1}%
    \expandafter\newcommand\csname only#1\endcsname[1]{##1}%
  }{%
    \excludecomment{#1}%
    \expandafter\newcommand\csname only#1\endcsname[1]{}%
  }}%
}

\newcommand{\versionlegend}{\ifdefstring{\version}{ALL}{%
  \noindent\textbf{Key:}\ver@legend\par}{}}
\makeatother

\defineversion{proprietarySDSS}{red!75!black}
\defineversion{publicAPW}{blue!75!black}
\defineversion{publicAPJ}{green!50!black}

\usepackage[hang,flushmargin]{footmisc}

\usepackage{styles/todo_notes}
\usepackage{styles/abbreviations}

\newcommand{\abnd}[2]{\ensuremath{[{\rm #1}/{\rm #2}]}}

\makeatletter
\renewcommand{\unit}[1]{%
    \,\mathrm{#1}\checknextarg}
\newcommand{\checknextarg}{\@ifnextchar\bgroup{\gobblenextarg}{}}
\newcommand{\gobblenextarg}[1]{\,\mathrm{#1}\@ifnextchar\bgroup{\gobblenextarg}{}}
\makeatother

\newif\ifstartedinmathmode
\newcommand{\msun}{%
  \relax\ifmmode\startedinmathmodetrue\else\startedinmathmodefalse\fi
  {\ifstartedinmathmode\unit{M_{\odot}}\else$\unit{M_{\odot}}$\fi}\xspace%
}

\newif\ifstartedinmathmode
\newcommand{\rsun}{%
  \relax\ifmmode\startedinmathmodetrue\else\startedinmathmodefalse\fi
  {\ifstartedinmathmode\unit{R_{\odot}}\else$\unit{R_{\odot}}$\fi}\xspace%
}

\begin{document}


\title{\gaia BH15: an ancient, massive, proto-Milky Way black hole}

\newcommand{\cca}{\affiliation{Center for Computational Astrophysics, Flatiron Institute, 162 Fifth Ave, New York, NY, 10010, USA}}
\newcommand{\cmu}{\affiliation{McWilliams Center for Cosmology and Astrophysics, Department of Physics, Carnegie Mellon University, Pittsburgh, PA 15213, USA}}
\newcommand{\arizona}{\affiliation{University of Arizona, Department of Astronomy \& Steward Observatory, 933 N. Cherry Ave., Tucson, AZ 85721, USA}}
\newcommand{\UW}{\affiliation{Department of Astronomy, University of Washington, Seattle, WA, 98195}}
\newcommand{\Adler}{\affiliation{The Adler Planetarium, 1300 South DuSable Lake Shore Drive, Chicago, IL, 60605, USA}}
\newcommand{\OSU}{\affiliation{Department of Astronomy, The Ohio State University, Columbus, OH 43210, USA}}
\newcommand{\UNC}{\affiliation{Department of Physics and Astronomy, University of North Carolina at Chapel Hill, 120 E. Cameron Ave, Chapel Hill, NC, 27514, USA}}
\newcommand{\UChicago}{\affiliation{Department of Physics, The University of Chicago, 5640 South Ellis Avenue, Chicago, IL 60637, USA}}
\newcommand{\monash}{\affiliation{School of Physics and Astronomy, Monash University, Melbourne, VIC 3800, Australia}}
\newcommand{\edinburgh}{\affiliation{Institute for Astronomy, University of Edinburgh, Royal Observatory, Blackford Hill, Edinburgh EH9 3HJ, UK}}
\newcommand{\MIT}{\affiliation{MIT Kavli Institute for Astrophysics and Space Research, 70 Vassar St, Cambridge, MA 02139, USA}}

\author[0000-0001-6147-5761]{Tom Wagg}
\altaffiliation{Co-first author}
\cca{}
\email{tomjwagg@gmail.com}

\author[0009-0009-1395-443X]{Danny Horta}
\altaffiliation{Co-first author}
\edinburgh{}
\email{dhorta@roe.ac.uk}

\author[0000-0003-0872-7098]{Adrian~M.~Price-Whelan}
\cca{}
\email{aprice-whelan@flatironinstitute.org}

\author[0000-0003-0174-0564]{Andrew~R.~Casey}
\cca{}
\monash{}
\email{acasey@flatironinstitute.org}

\author[0000-0002-4863-8842]{Alexander Ji}
\UChicago{}
\email{alexji@uchicago.edu}

\author[0000-0002-0572-8012]{Vedant Chandra}
\MIT{}
\email{chandra@mit.edu}


\correspondingauthor{Tom Wagg}
\email{twagg@flatironinstitute.org, tomjwagg@gmail.com}

\begin{abstract}
    The discovery of \gaia BH15, a $37\msun$ dormant black hole (BH) with a $0.8\msun$ giant companion, was recently announced by \citet{GaiaCollaboration2026_DR4_BHs}. We conduct a joint dynamical, chemical, and temporal analysis of the system to determine its origin within the Milky Way. We use the present-day kinematics to compute the Galactic orbit of this BH through the Milky Way with \gala. We find that the orbit is highly radial, has low orbital energy and has a generally halo-like orbit in other kinematics (eccentricity, $e=0.87\pm0.05$) and action space.
    For the luminous companion of BH15, a data-driven model trained on SDSS-V DR19 APOGEE stellar parameters and applied to its \gaia RVS spectrum yields $\abnd{M}{H} = -1.62 \pm 0.11$, $\abnd{\alpha}{M} = 0.34 \pm 0.02$, and [(C+N)/M]$ = 0.00 \pm 0.06$.
    We infer a minimum age of $11.5$ Gyr for BH15 based on the present-day properties of its stellar companion. From comparing BH15's dynamics, chemistry, and age with known accreted and \is Milky Way populations, we find that BH15 is most likely associated with the oldest stellar populations formed in the Milky Way, the \is proto-Galaxy. Future follow-up observations of BH15's stellar companion with high-resolution spectroscopy would provide interesting data to chemically characterize this intriguing system in more detail.
\end{abstract}





\section{Introduction}

The Milky Way is expected to host $10^7$--$10^8$ stellar-mass black holes \citep[BH; e.g.,][]{Olejak+2020:2020A&A...638A..94O, Wagg+2026:underworldI}, yet until recently most Galactic BHs were found via their accretion from a stellar companion in an X-ray binary \citep[e.g.][]{Corral-Santana+2016}. Dormant (non-accreting) BHs in wide orbits around stellar companions are expected to far outnumber BHs in X-ray binaries \citep[e.g.,][]{Breivik+2017:2017ApJ...850L..13B,Chawla+2022:2022ApJ...931..107C,Nagarajan+2025:2025PASP..137d4202N,Wagg+2026:underworldI}. These BHs are not believed to have undergone any prior accretion episodes \citep[e.g.,][]{Chawla+2022:2022ApJ...931..107C} and hence offer a more pristine view of BHs and their mass function.

Observations from the \gaia mission \citep{Perryman+2001:2001A&A...369..339P, GaiaCollaboration+2016:2016A&A...595A...1G} have finally revealed the population of dormant BHs in earnest, with the detection of three BHs before the release of DR4 \citep{El-Badry+2023:2023MNRAS.518.1057E_GaiaBH1, Chakrabarti+2023:2023AJ....166....6C_GaiaBH1_alt, El-Badry+2023:2023MNRAS.521.4323E_GaiaBH2, Tanikawa+2023:2023ApJ...946...79T_GaiaBH2_candidate,GaiaCollaboration+2024:2024AA...686L...2G_GaiaBH3}, 23 additional discoveries in the DR4 release \citep{GaiaCollaboration2026_DR4_BHs,Fabricius+2026:2026arXiv261202792F}, and very recently another detection based on DR4 data \citep{El-Badry+2026:2026arXiv261205617E_BH27}.

The Galactic orbits of the \gaia BHs offer additional constraints on the formation of BHs. BH kinematics provide a useful constraint on whether they received a strong natal kick \citep[e.g.,][]{Nagarajan+2025:2025PASP..137c4203N}. Moreover, it remains an open question what fraction of dormant BH binaries are formed dynamically or through isolated binary evolution \citep[e.g.,][]{El-Badry+2024:2024OJAp....7E..38E_BH3_formation,MarinPina+2026:2026arXiv261018601M,Mapelli+2026:2026A&A...713A..58M, MarinPina+2026:2026arXiv261204307M}. \gaia BH3 has been shown to be associated with ED-2, hinting at a potential dynamical formation scenario \citep{Balbinot+2024:2024A&A...687L...3B, MarinPina+2026:2026A&A...712A.161M}. Further associations between halo substructures and other BHs could help to inform this problem.

\gaia BH15 is a particularly interesting BH that was detected in \gaia DR4. Although the majority of this new sample of BHs have masses around $10\msun$ and solar-like metallicities, \gaia BH15 exhibits similar characteristics to \gaia BH3. \gaia BH15 is the most massive dormant BH detected to date, with a BH mass of $37.4\pm1.7\msun$; its stellar companion is also metal-poor ($\abnd{M}{H} = -1.29$\footnote{In a later section we show that we find a lower metallicity of $\abnd{M}{H} \approx -1.7$. This metallicity is the reported value from the discovery paper and is based on \citet{Andrae+2023:2023ApJS..267....8A}.}) like BH3 \citep{GaiaCollaboration2026_DR4_BHs}. \citet{GaiaCollaboration2026_DR4_BHs} highlighted that \gaia BH15 has a low-energy, retrograde orbit, and may be an accreted object. In this analysis we consider in more detail the potential origin of \gaia BH15 by analysing the chemical-dynamical properties of its companion giant star.

There are multiple stellar populations containing stars with halo-like orbits that \gaia BH15 could plausibly be associated with. For example, the local stellar halo ($d_{\odot}<4$ kpc) is dominated by the debris of a single massive, radially anisotropic accretion event, \gaia-Sausage-Enceladus \citep[GSE,][]{Belokurov+2018:2018MNRAS.478..611B, Helmi+2018:2018Natur.563...85H, Hayes2018, Haywood2018, Mackereth2019}\footnote{Although see counter arguments by \citet{Donlon2022,Donlon2023}.}, which is postulated to have underwent a merger with the Milky Way approximately 8--10 Gyr ago \citep{Gallart+2019:2019NatAs...3..932G, Bonaca+2020:2020ApJ...897L..18B, Naidu+2021:2021ApJ...923...92N,Horta2024}. Along those lines, abundance measurements from \textsl{APOGEE} \citep{Majewski+2017:2017AJ....154...94M} have revealed an earlier building block of comparable mass, \heracles \citep{Horta+2021:2021MNRAS.500.1385H}; the debris from this system are confined to low-energy orbits within $\approx5\unit{kpc}$ of the Galactic centre. While there has been some debate over whether \heracles is a distinct accreted system, part of the oldest stars formed \textit{in situ} \citep{Belokurov+2022:2022MNRAS.514..689B, Rix+2022:2022ApJ...941...45R}, or due to potential artefacts in the APOGEE selection function \citep{Lane+2022:2022MNRAS.510.5119L}, follow-up work has shown that \heracles appears to be a real population that has statistically significant chemical differences from other spatially overlapping populations \citep{Horta+2023:2023MNRAS.520.5671H, Horta2025_proto, Massari2026}, reinforcing the claims from the original discovery (see also the complementary results from \citealt{Massari2019, Kraken2020}). 

In addition to these building-block systems, recent results have provided evidence for a primordial \textit{in-situ} population, commonly referred to as Aurora or the poor-old heart \citep{Belokurov+2022:2022MNRAS.514..689B,Rix+2022:2022ApJ...941...45R} which, together with the oldest building blocks, trace the chaotic proto-Galaxy. This population appears confined within the inner $\approx 3$~kpc of the Milky Way based on \gaia DR3 XP spectra, and constitutes the initial $\sim 10^8 M_\odot$ of stellar mass formed by the Milky Way prior to the spin-up of its Galactic disk \citep{Rix+2022:2022ApJ...941...45R, Belokurov+2022:2022MNRAS.514..689B, Chandra+2024:2024ApJ...972..112C, Kurbatov2024}.

In this paper, we investigate the origin of \gaia BH15. We consider its origin from three independent perspectives. First, we take a dynamical approach, computing its Galactic orbit in the Milky Way and comparing to GSE, \heracles, and \is populations (Section~\ref{sec:dynamics}). Second, we characterise the system from a chemical perspective (Section~\ref{sec:chemistry}). Finally, we attempt to constrain the age of \gaia BH15's companion and show its ancient nature (Section~\ref{sec:ages}).

\section{Data and Methods}\label{sec:methods}

A summary of the properties of BH15 are in Table~\ref{tab:bh15-summary}.

\subsection{\gaia BH15 data}\label{sec:bh15_data}

We use the present-day position and velocity of \gaia BH15 as reported in \citet{GaiaCollaboration2026_DR4_BHs} and included in the performance verification dataset. \gaia BH15 has a right ascension and declination of $(\alpha, \delta) \sim (270.82, -17.48) \unit{deg}$, proper motions of $(\mu_{\alpha*}, \mu_\delta) = (-5.84 \pm 0.06, -20.17 \pm 0.05) \unit{mas}{yr^{-1}}$, a parallax of $\varpi_{\rm corr} = 0.369 \pm 0.017 \unit{mas}$, and a systemic line-of-sight velocity of $v_{\rm LOS} = -81.67 \pm 0.87 \unit{km}{s^{-1}}$.

\subsection{Orbital actions and parameters}
\label{sec:actions}

We compute orbital actions and other orbital summary parameters (e.g., guiding radius) for all \gaia DR4 sources with a reported radial velocity (i.e., every source in the \texttt{GaiaSourceWithRv} table). We first correct each parallax for the tentative zero-point offset that comes with DR4 (\texttt{tentative\_parallax\_bias}) and compute the distance as the inverse of the corrected parallax. We then transform the astrometry and radial velocity to Galactocentric coordinates using Astropy with a Sun--Galactic center distance of $R_0 = 8.275\unit{kpc}$ \citep{GRAVITY2021}, a solar height relative to the midplane of $z_\odot = 20.8\unit{pc}$ \citep{Bennett2019}, and a solar velocity relative to the Galactic center $\vec{v}_\odot = (8.4, 251.8, 8.4)\unit{km}{s^{-1}}$ \citep{Hunt2022}. We use the \texttt{MilkyWayPotential(version=`v2')} model of the Milky Way's gravitational potential from \gala as in Section~\ref{sec:orbit_integration}.

We compute actions with the St\"ackel fudge \citep{Binney2012} as implemented in \gala \citep{gala}. The accuracy of this method depends on the focal length $\Delta$ of the prolate spheroidal coordinate system, so we choose $\Delta$ separately for each star in two iterations. In the first iteration, we estimate a star's orbital frequencies using a value of $\Delta$ computed only at its present-day position. We then integrate the orbit for four times the longest of these orbital periods (clipped to a maximum of $32\unit{Gyr}$), using a leapfrog integrator with a time step of $0.5\unit{Myr}$. In the second iteration, we set $\Delta$ to the median of the local focal-length estimates along this integrated orbit \citep{Sanders2012} and recompute the actions, angles, and frequencies at the present-day phase-space position. From the integrated orbit we also compute the orbital energy $E$ and angular momentum $\vec{L}$ and average them along the orbit. We compute the orbital pericenter $r_{\rm peri}$, apocenter $r_{\rm apo}$, and maximum $z$ height $z_{\rm max}$ as the mean of the orbit's successive turning points in $r$ and $|z|$ over its orbit. The eccentricity is then $e = (r_{\rm apo} - r_{\rm peri})/(r_{\rm apo} + r_{\rm
peri})$.

To propagate observational uncertainties, we draw 12 samples from each star's error distribution using the full \gaia astrometric covariance matrix (positions, parallax, and proper motions, including their correlations) together with the radial velocity uncertainty, using \texttt{pyia} \citep{pyia:v2}. We discard error samples with negative parallaxes or non-finite orbital values. We repeat the full procedure for each error sample, including the per-sample choice of $\Delta$ and orbit integration, and we estimate uncertainties on all derived quantities
from the spread of the samples.

\subsection{Stellar parameters and abundances from \gaia DR4 spectra}\label{sec:stellar_sample}
\onlypublicAPJ{
We trained a model of \gaia\ DR4 XP spectra using gradient-boosted trees \citep{Chen:2016} to predict stellar labels ($T_{\rm eff}$, $\log{g}$, [M/H], [$\alpha$/M], [C/M], [N/M]).
Briefly, the method largely follows \citet{Andrae:2023} and was motivated by \citet{ArdernArentsen:2025} and \citet{Kane:2025}. Specifically, we computed synthetic photometry in 31 bands from XP spectra, and we we build a \texttt{XGBoost} model given the following features: all XP coefficients, the computed synthetic photometry, parallaxes, and reddening values. The training sample is a combination of ASPCAP labels from SDSS-V DR19 \citep{SDSSDR19}, BOSS MINESweeper results from SDSS DR20 \citep{Chandra:2026}, OB-type stars from DR20 \citep{Rix:2026}, public H3 labels \citep{Conroy:2022}, and a selection of high-resolution metal-poor stars \citep[e.g., JINAbase and SAGA;][]{Abohalima:2018,Suda:2008}. In this model, each label is regressed separately, and thus the [C/M] and [N/M] labels primarily depend on ASPCAP, hence the ASPCAP training set is restricted to stars where ASPCAP reports reliable abundances of [C/M] and [N/M]. We estimate uncertainties by cross-validation on the training set. 
}

\onlypublicAPW{
The luminous companion to BH15 is sufficiently bright ($G =12.87$) that it has a reliable \gaia\ RVS spectrum in DR4 \citep{Sartoretti+2026:2026arXiv261205093S}.
We use a data-driven model for the RVS spectra to do a ``label transfer'' from public SDSS-V DR19 APOGEE stellar labels \citep{SDSSCollaboration+2026:2026ApJS..285....9S, Kollmeier2026, Meszaros:2025, GarciaPerez+2016:2016AJ....151..144G, Majewski+2017, Wilson+2019:2019PASP..131e5001W} to the RVS spectra.
The model we adopt is an extension of \textit{The Cannon} \citep{Ness+2016:2016ApJ...823..114N, Casey+2016:2016arXiv160303040C}, which includes some model structure that we used in \textit{Lux} \citep{Horta+2025:2025AJ....169..314H} --- we refer to the hybrid model as the ``generalized Cannon'' \citep{Tajer:inprep} and we implement it using the \texttt{pollux} package.\footnote{\url{https://github.com/adrn/pollux}}

As in \textit{The Cannon}, we model the normalized flux in each pixel for each RVS spectrum as a quadratic polynomial in the stellar labels. 
However, here we treat the labels as latent variables that are inferred for each star, rather than as fixed inputs. Therefore, this model can be applied to stars to handle uncertainties or missing labels (which also lets us keep training stars with missing labels).
As in \textit{Lux}, each star also has latent parameters that are not tied to any label (here we use four additional latent parameters). 
These enter the flux linearly, so they absorb correlated residuals (e.g., from imperfect continuum normalisation or other systematics) that could otherwise bias the inferred labels. 
Each pixel also has a fitted intrinsic scatter that we add in quadrature to the reported flux uncertainties. 

We use the mean RVS spectra of all $\sim$9.9 million DR4 sources with RVS S/N $> 20$, restricted to the wavelength range between 846.7 and 869.9\,nm, which has finite flux values for nearly all stars. 
We select red giant branch stars using extinction-corrected, $G_{\rm BP} - G_{\rm RP}$ color and absolute magnitude $M_G$ using the DR4 extinction estimates and parallaxes (corrected for the parallax zero-point with \texttt{tentative\_parallax\_bias} and keeping only stars with high parallax signal-to-noise (S/N), $\varpi/\sigma_\varpi > 5$).
This selection results in $\sim$4.8 million giants, including the companion of BH15. 
We cross-match SDSS-V DR19 to \gaia DR4 using the \gaia DR3 source identifiers provided with the DR19 data through the \gaia \texttt{dr3\_neighbourhood} table. 
We train and predict six stellar labels: $T_{\rm eff}$, $\log g$, and the ASPCAP bulk abundances \abnd{M}{H}, \abnd{\alpha}{M}, \abnd{C}{M}, and \abnd{N}{M}. 
We use 40,301 giants with reliable ASPCAP results (\texttt{flag\_bad} false, APOGEE S/N $> 70$) and RVS S/N $> 30$, downsampled to cover $T_{\rm eff}$, $\log g$, and \abnd{M}{H} roughly uniformly, as the training sample. 
We hold out a further 15,000 random giants for validation. 
We obtain labels for stars using the trained model by optimizing each star's latent parameters (stellar labels plus extra latent parameters) with the model fixed. 
For the companion of BH15, since this is a generative model, we also generate samples from the posterior over the latent parameters using Markov Chain Monte Carlo with the No-U-Turn Sampler \citep{Hoffman+2011:2011arXiv1111.4246H}.

We estimate uncertainties on the predicted labels using values predicted for the held-out validation sample. 
We find scatter between our predicted labels and the ASPCAP values of: $\sigma_{T_{\rm eff}} = 49\unit{K}$, $\sigma_{\log g} = 0.17$, $\sigma_{\abnd{M}{H}} = 0.06$, $\sigma_{\abnd{\alpha}{M}} = 0.04$, $\sigma_{\abnd{C}{M}} = 0.09$, and $\sigma_{\abnd{N}{M}} = 0.12$.
However, these values are averages over the full validation sample, which is dominated by near-solar-metallicity giants with high-S/N RVS spectra.
The accuracy of the predicteed labels degrades for metal-poor stars and at lower S/N.
Also, relevant for the companion to BH15, we find that the posterior uncertainties underestimate the prediction errors: 
For the validation sample, we find that these are likely underestimated by a factor of 1.4--2.0 (depending on the label). 
For the companion of BH15 in particular, the relevant comparison is that the posterior uncertainties are smaller than the scatter for comparable validation stars. 
We therefore estimate empirical uncertainties for the BH15 companion from 76 validation giants that are most similar in stellar parameters to the BH15 companion (stars with $|\Delta T_{\rm eff}| < 300\unit{K}$ and $|\Delta \log g| < 0.4$ compared to its inferred values, and with RVS S/N $< 50$).
The robust scatters from this comparison sample are $\sigma_{T_{\rm eff}} = 100\unit{K}$, $\sigma_{\log g} = 0.22$, $\sigma_{\abnd{M}{H}} = 0.17$, $\sigma_{\abnd{\alpha}{M}} = 0.09$, and $\sigma_{[{\rm (C+N)/M}]} = 0.09$, which we adopt as the uncertainties on the BH15 companion's labels. 
All of these uncertainties are relative to the ASPCAP scale and do not include systematic uncertainties in ASPCAP itself.

Our predicted abundances for the companion of BH15 are given in Table~\ref{tab:bh15-summary}.

}

\subsection{Disk comparison samples}\label{sec:disc_selection}

We separate the stars with labels from Section~\ref{sec:stellar_sample} into low-$\alpha$ disk and high-$\alpha$ disk populations
using their metallicities, \abnd{M}{H}, and $\alpha$-element abundances, $\abnd{\alpha}{M}$. Analogous to \citet[Eq.~1]{Weinberg+2019:2019ApJ...874..102W}, we separate the two disks with a piecewise-linear
boundary in the $\abnd{\alpha}{M}$--\abnd{M}{H} plane,
\begin{equation}
    \label{eq:alpha_separator}
    \begin{cases}
        0.15, & \abnd{M}{H} < -0.3, \\
        0.15 - 0.238 \, \left( \abnd{M}{H} + 0.3 \right), & -0.3 \le \abnd{M}{H} \le 0.12, \\
        0.05, & \abnd{M}{H} > 0.12,
    \end{cases}
\end{equation}
which falls linearly from 0.15 at $\abnd{M}{H} = -0.3$ to 0.05 at $\abnd{M}{H} = 0.12$. We then assign stars as part of the high-$\alpha$ disc if they lie above this separator and have metallicities of $\abnd{M}{H} \ge -1.0$. Stars are assigned as part of the low-$\alpha$ disc if they are below the separator and have metallicities of $\abnd{M}{H} \ge -0.7$. The stricter metallicity floor for the low-$\alpha$ disc ensures that accreted
debris (such as \gse) is not included in the disc.

\subsection{Building block selection criteria}\label{sec:halo_selection}

Several distinct stellar populations could potentially overlap with the chemodynamics of BH15's companion: the ancient accretion event \gse, the inner galaxy building block \heracles, and the\ \is, pre-disk Milky Way ``proto-Galaxy''. 
We select stars from these populations based on the SDSS-IV \textsl{APOGEE-2} survey's DR17 \citep{Majewski+2017:2017AJ....154...94M, Abdurrouf:2022}
with stellar parameters and chemical abundances derived using ASPCAP \citep{Jonsson:2020}. 

We select \gse stars following \citet{Horta+2023:2023MNRAS.520.5671H}, but instead of applying an orbital energy (which depends on the assumed Galactic potential) and angular momentum cut, we instead apply the following cuts to obtain a sample that is purer with minimal \is contamination: $e>0.8$, \abnd{Mg}{Mn}$>0.15$, and \abnd{Al}{Fe}$<-0.1$. Note that other \gse selections are possible \citep[e.g.,][]{Carrillo+2024:2024MNRAS.527.2165C}.
For the selection of \heracles stars, we follow the definition from \citet{Horta+2023:2023MNRAS.520.5671H} again with \textsl{APOGEE} DR17.

Though it is debated whether \heracles is distinct from the proto-galaxy, here we treat it as a separate component by selecting metal-poor, high-$\alpha$ stars with relatively high Al abundances to cut out accreted stars. Motivated by \citet{Belokurov+2022:2022MNRAS.514..689B} and using their quality cuts, we take DR17 stars with $\abnd{Al}{Fe} > -0.075$ and $\abnd{Fe}{H} < -1.3$, removing their kinematic requirement, resulting in 216 proto-galaxy stars.

\subsection{Orbit integration method}\label{sec:orbit_integration}

We use \gala \citep[v1.12.0,][]{gala_JOSS,gala_23003195} to compute the Galactic orbit of \gaia BH15. We integrate it backwards for 5 Gyr, using an adaptive integration scheme \citep[\texttt{DOPRI853Integrator} in \gala,][]{dopri}. For the Milky Way potential, we use the \gala \texttt{MilkyWayPotential(version=`v2')}, which is fit to observations of the Milky Way rotation curve, the shape of the phase-space spiral in the solar neighbourhood, and a compilation of recent mass measurements of the Milky Way \citep{Eilers+2019:2019ApJ...871..120E, Darragh-Ford+2023:2023ApJ...955...74D}. We assume that this potential is static and isolated.

We sample 1000 times from the present-day position and velocity of each object, assuming Gaussian uncertainties on each component and accounting for correlations, and integrate the orbit in each case. We use these sampled orbits to compute uncertainties on the resulting orbital summary statistics.

\begin{figure}
    \centering
    \includegraphics[width=\columnwidth]{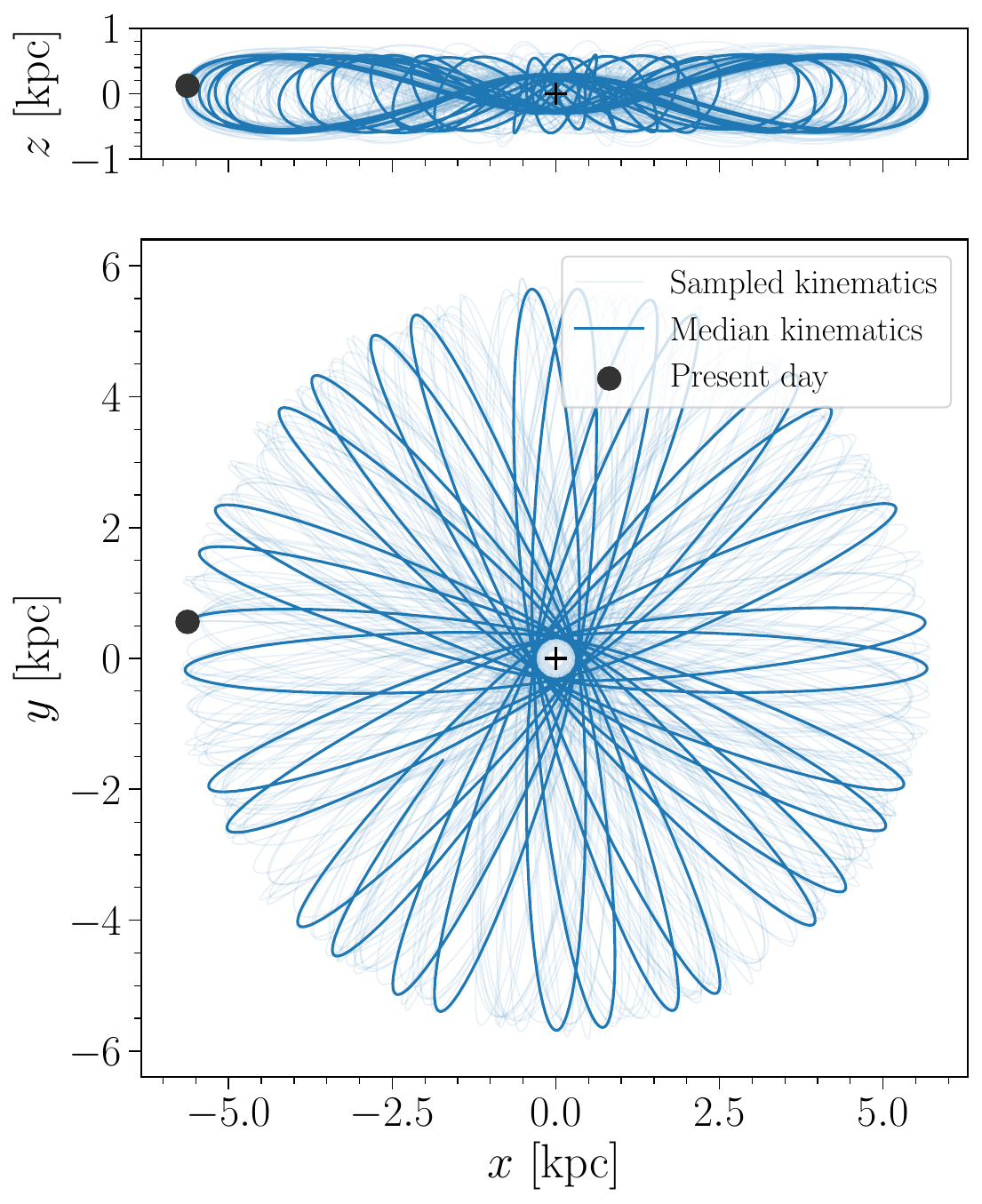}
    \caption{The Galactocentric orbit of BH15 is highly eccentric and confined to the inner Galaxy, yet reasonably constrained to the Galactic plane. The bottom panel shows a face-on view in Galactocentric $x$--$y$ while the top panel shows a side-on view in $x$--$z$. The solid blue curve shows the orbit based on the median reported kinematics, while the faint semi-transparent curves show a subset of the sampled orbits. The Galactic centre is shown by the black $+$ symbol, with the Sun located at $x=-8.275$ kpc.}
    \label{fig:orbit}
\end{figure}





\section{Galactic orbit of \gaia BH15}\label{sec:dynamics}

The Galactic orbit of \gaia BH15 is shown in Figure~\ref{fig:orbit}. The orbit is highly eccentric with an apocenter of $5.5 \pm 0.11 \unit{kpc}$ and a pericenter of only $0.48 \pm 0.16 \unit{kpc}$, which gives a Galactic orbital eccentricity of $0.87 \pm 0.05$. However, the orbit generally remains reasonably constrained to the Galactic plane, reaching a maximum height of $z_{\rm max} = 1.0 \pm 0.9 \unit{kpc}$ over its orbit. This value is more uncertain as slight changes in the velocity can alter how it approaches the Galactic centre, which has an outsized effect on its overall orbit.

\begin{table}
    \centering
    \input{tables/bh-15.tex}
    \caption{Present-day position, kinematics, orbital properties, and element abundances of \gaia BH15. The kinematic and orbital values and uncertainties are based on the mean and standard deviation of 1000 samples of its position, parallax, proper motions, and radial velocity. The Galactocentric cartesian coordinates are given by $x$, $y$ and $z$, in a frame with the Sun at $x = -8.275$\,kpc and $z$ increasing towards the north Galactic pole. $v_\phi$, $v_R$ and $v_z$ are the azimuthal, radial (positive away from the Galactic centre) and vertical (positive towards the north Galactic pole) components of its velocity in Galactocentric cylindrical coordinates.}
    \label{tab:bh15-summary}
\end{table}

\begin{figure}
    \centering
    \includegraphics[width=\columnwidth]{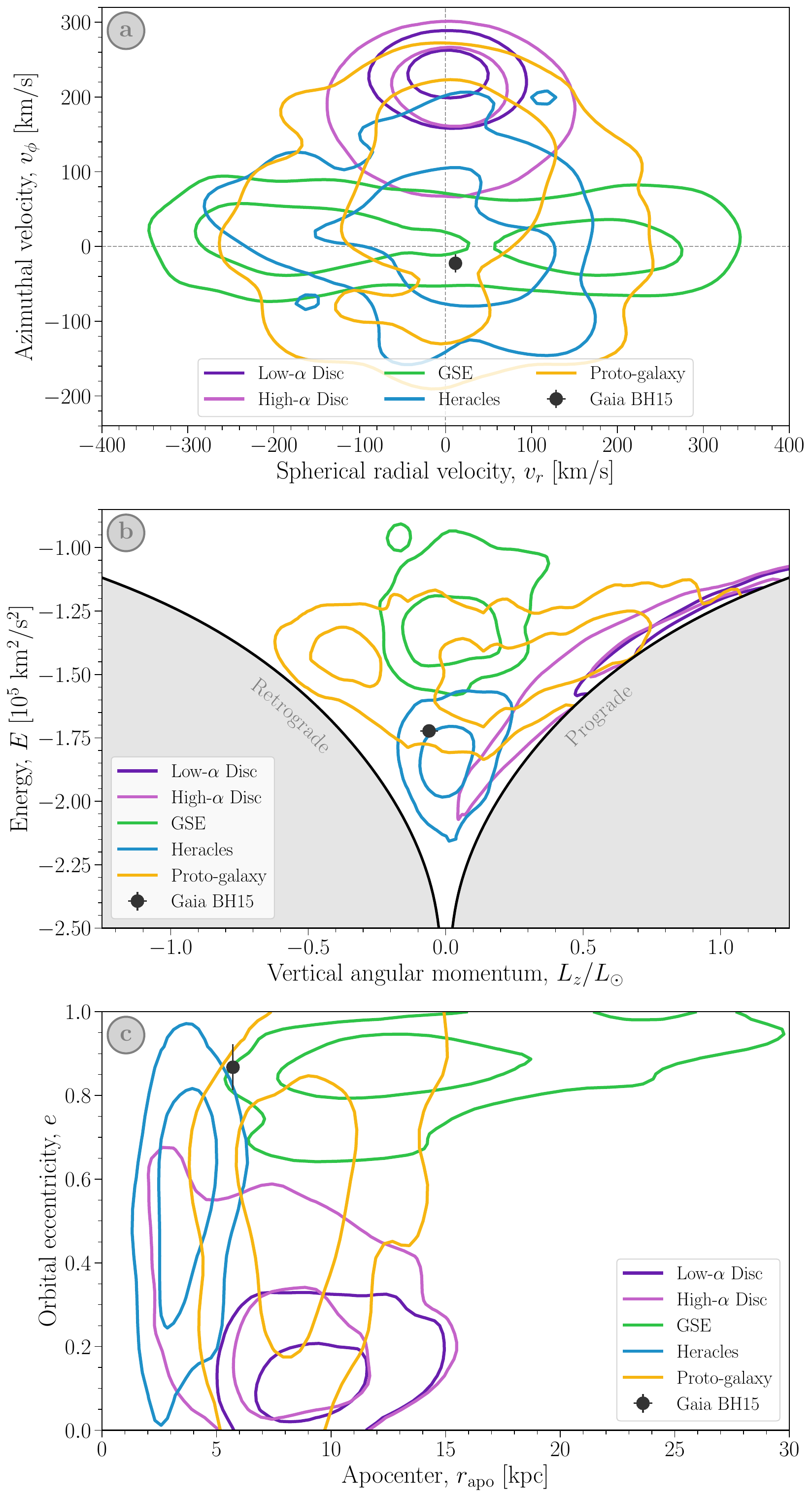}
    \caption{A dynamical comparison between \gaia BH15, the Milky Way discs, \gse, \heracles, and an \is proto-Galaxy sample. \gaia BH15 is shown with its sampled kinematics based on reported DR4 uncertainties. The contours show the 50\% and 90\% contours for each of the comparison populations (see Sections~\ref{sec:stellar_sample}~\&~\ref{sec:halo_selection} for details on their selection). \textbf{Top:} The spherical radial velocity against azimuthal velocity shows that \gaia BH15 aligns well with \gse, \heracles, and \is proto-Galaxy populations. \textbf{Middle:} The vertical angular momentum against orbital energy shows that \gaia BH15 has a low-energy, retrograde orbit. \textbf{Bottom:} The apocenter against the orbital eccentricity shows that \gaia BH15 is constrained to the inner Galaxy on a highly eccentric orbit.}
    \label{fig:dynamics_plots}
\end{figure}

We first consider the present-day kinematics of \gaia BH15. In Figure~\ref{fig:dynamics_plots}a, we show the spherical radial velocity, $v_r$, against the azimuthal velocity, $v_\phi$. We also illustrate the identified debris of the \gse (green) and \heracles (blue), the low-/high-$\alpha$ discs (purple and pink, respectively), and a sample of \textit{in situ} proto-Galaxy stars (yellow). In this plane, one can note the disc stars have large prograde rotation speeds, while having little additional radial velocity. In contrast, the \gse displays its eponymous ``sausage'' shape, extending to large radial velocities without any significant rotation. \heracles and the \is proto-Galaxy sample similarly prefer lower azimuthal velocities, though have tails towards the disc stars, especially for the \is proto-Galaxy. \gaia BH15 is clearly separated from the disc stars in this plane, and shows strong alignment with \gse, \heracles, and \is proto-Galaxy, displaying radial and azimuthal velocities close to $0$ km s$^{-1}$ (expected for a star at apocentre, see Figure~\ref{fig:orbit}).

The separation between \gse and \heracles is clearer in orbital energy and angular momentum, with the \is proto-Galaxy bridging both populations. From the present-day Galactocentric position, $\vec{r} = (x, y, z)$, and velocity, $\vec{v} = (v_x, v_y, v_z)$, of the object one can calculate the Galactic orbital energy, $E$, as the sum of the kinetic energy and potential energy at present day. $E = \frac{1}{2} v^2 + \Phi(\vec{r})$, where $\Phi$ is the Galactic gravitational potential, and $v = ||\vec{v}||$ is the Galactic orbital speed. The vertical angular momentum is calculated as $L_z = x v_y - y v_x$.

We compare the vertical angular momentum and orbital energy in Figure~\ref{fig:dynamics_plots}b. The disc stars are restricted to higher values of $L_z$ and are close to the minimum orbital energy allowed for a given $L_z$ (shown by the black line and shaded region), indicating circular orbits. In this plane, \gaia BH15 appears to overlap with the \heracles and \is proto-Galaxy population, with a radial orbit that is mildly retrograde. This result is in agreement with the initial estimates from \citet{GaiaCollaboration2026_DR4_BHs}, despite the fact that we used a different Galactic potential. 


Lastly, we consider the full orbits of \gaia BH15 and the comparison populations. In Figure~\ref{fig:dynamics_plots}c we show the Galactic eccentricity, $e$, as a function of apocenter orbital radius. The apocenter indicates the closest distance to the Galactic centre over the course of the orbit, while the eccentricity is calculated from the apocenter and pericenter radii as $e = (r_{\rm apo} - r_{\rm peri}) / (r_{\rm apo} + r_{\rm peri})$. The low-$\alpha$ disc has typically larger apocenter distances ($r_{\rm apo} > 5 \unit{kpc}$) and low eccentricities ($e < 0.3$). The high-$\alpha$ disc is more heated and extends to closer apocenter radii. The high-eccentricity, low-apocenter tail of the high-$\alpha$ disc is likely representative of the primordial \is population close to the Galactic centre. \gaia BH15 has a relatively smaller apocenter radius of $5.5 \pm 0.11 \unit{kpc}$, but a large eccentricity of $0.87 \pm 0.05$. As a result, it sits between the 90\% contours for \gse and \heracles, and sits just on the boundary of the \is proto-Galaxy contour. However, we note that the \gse, \heracles, and \is proto-Galaxy samples are restricted ones aimed at maximising purity, and are therefore only representative of the core of the population; it is likely that the tails of \gse, \heracles, and \is proto-Galaxy extend slightly beyond the boundaries in the $e$-$r_{\rm apo}$ plane.



\section{Chemical make-up of the BH15 system}\label{sec:chemistry}


\begin{figure*}
    \centering
    \includegraphics[width=\textwidth]{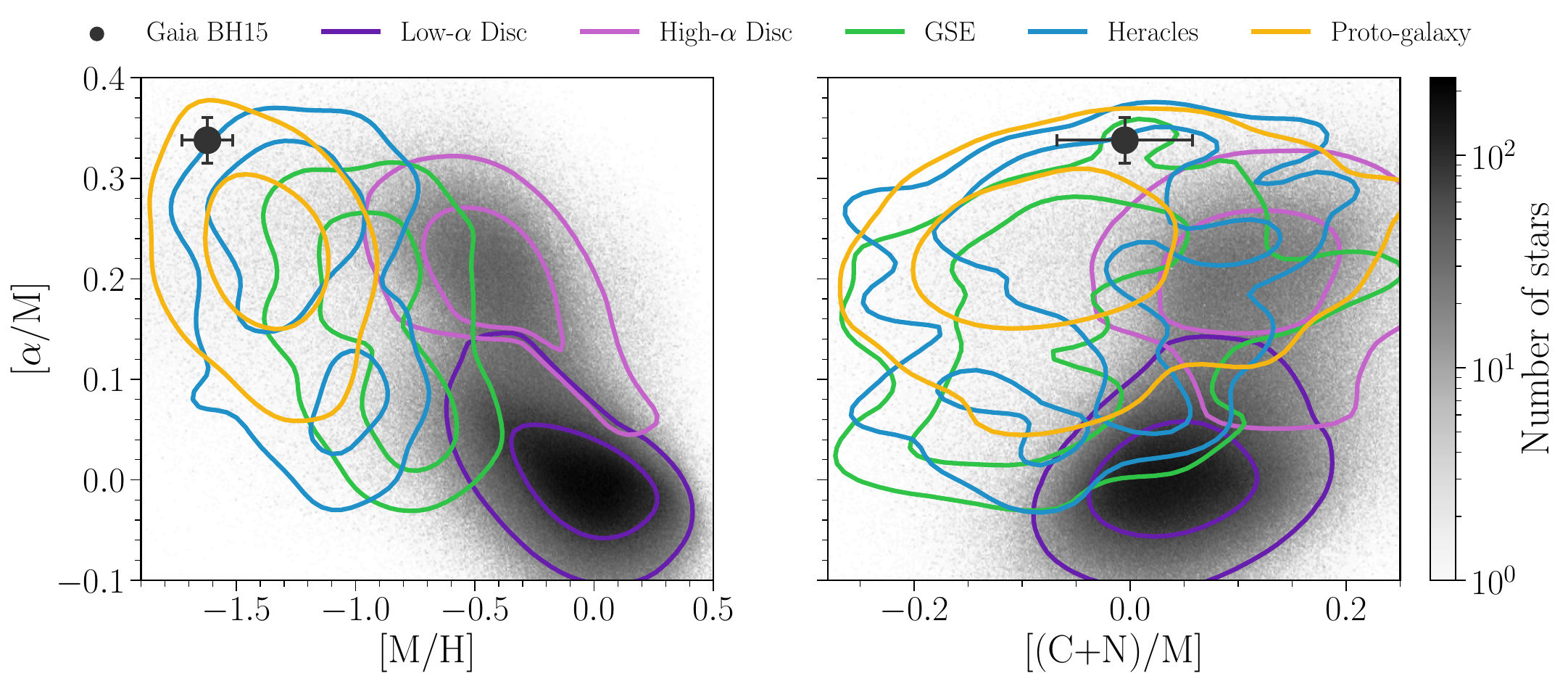}
    \caption{A chemical view of \gaia BH15. The background densities show our sample of \gaia DR4 stars with RVS and XP abundance measurements (see Section~\ref{sec:methods} for the specific selection). The contours are defined as in Figure~\ref{fig:dynamics_plots}. \textbf{Left:} The Tinsley--Wallerstein diagram; specifically, the bulk metallicity, \abnd{M}{H}, against the bulk $\alpha$-element abundance, $\abnd{\alpha}{M}$. \textbf{Right:} The second panel uses the same y-axis, but compares it to the ratio of carbon and nitrogen to bulk metals. In both diagrams, BH15 overlaps with the \is proto-Galaxy, and, to a lesser extent also the \heracles debris.}
    \label{fig:chemistry}
\end{figure*}

In this Section we characterise the chemical compositions of BH15's giant star companion with the aim of ascertaining whether BH15 is an accreted system or part of \is-formed populations.

Figure~\ref{fig:chemistry} shows two key element abundance diagrams: the left panel shows the Tinsley--Wallerstein diagram (namely, [$\alpha$/M]--[M/H]); the right panel illustrates the [(C+N)/M]--[$\alpha$/M] plane. In red giant branch stars, the surface element abundance ratios of C and N are affected by dredge-up \citep{Iben+1967:1967ApJ...147..624I}, but the sum of both is not \citep[e.g.,][]{Martig+2016:2016MNRAS.456.3655M}. We use this figure to disentangle if BH15 is an accreted object or not, since accreted objects will present lower levels of [(C+N)/M] or [Al/M] at constant [$\alpha$/M] when compared to stars formed in the Milky Way disc \citep[e.g.,][]{Hawkins2015}. The element abundances used in both of these diagrams were determined as described in Section~\ref{sec:stellar_sample}.

The position of BH15 in both these chemical planes reveals an interesting interpretation. At first glance, this system appears to overlap with the \heracles debris and the \is proto-Galaxy in all chemical diagrams, presenting
[M/H] $\approx-1.7$, [$\alpha$/M] $\approx0.4$, and [(C+N)/M] $\approx-0.05$.
Its [$\alpha$/M] abundance appears to be too high to be part of the \gse debris, and its [M/H] too low to be part of the high-/low-$\alpha$ discs. While the element abundance ratios measured for BH15 overlap with the \heracles debris, its defining element abundance (namely, [(C+N)/M]) appears to sit squarely on the \is proto-Galaxy sample, right in between the high-$\alpha$ disc and accreted populations (right panel of Figure~\ref{fig:chemistry}). 

\citet{Horta2025_proto} showed that the distribution of stars in the [Mg/Mn]--[Al/Fe] diagram (an analogue to the [$\alpha$/M]--[(C+N)/M] plane) is different for systems with different metallicities formed under different star formation histories. Because of a different star formation efficiency, the more massive \textit{in situ} proto-Galaxy population will inherently become more [Al/Fe]-rich (and by product of a similar logic, more [(C+N)/M]-rich) at lower [M/H] than lower-mass building blocks like \heracles; this is exactly what we find in Figure~\ref{fig:chemistry}. By product of the above logic, and the fact that BH15 overlaps squarely with the \is proto-Galaxy population in all element abundance and orbital diagrams, it is more likely that BH15 is part of the primordial \is proto-Galaxy population. However, we note that the uncertainty on our [(C+N)/M] measurement is $\approx0.1$ dex; it would be interesting to obtain higher resolution spectroscopic measurements and more precise [(C+N)/M] or [Al/Fe] abundance ratios to fully rule out the possibility of BH15 being part of the \heracles building block.

We additionally trained a model of \gaia DR4 XP spectra using gradient-boosted trees \citep{Chen:2016} to predict stellar labels ($T_{\rm eff}$, $\log{g}$, [M/H], [$\alpha$/M], [C/M], [N/M]). Briefly, the method largely follows \citet{Andrae:2023} and was motivated by \citet{ArdernArentsen:2025} and \citet{Kane:2025}. Specifically, we computed synthetic photometry in 31 bands from XP spectra, and we build a \texttt{XGBoost} model given the following features: all XP coefficients, the computed synthetic photometry, parallaxes, and reddening values. The training sample is a combination of ASPCAP labels from SDSS-V DR19 \citep{SDSSDR19,Meszaros:2025}, BOSS MINESweeper results from SDSS DR20 \citep{Chandra:2026}, OB-type stars from DR20 \citep{Rix:2026}, public H3 labels \citep{Conroy:2022}, and a selection of high-resolution metal-poor stars \citep[e.g., JINAbase and SAGA;][]{Abohalima:2018,Suda:2008}. In this model, each label is regressed separately, and thus the [C/M] and [N/M] labels primarily depend on ASPCAP, hence the ASPCAP training set is restricted to stars where ASPCAP reports reliable abundances of [C/M] and [N/M]. We estimate uncertainties by cross-validation on the training set.
As the $\alpha$-element abundances are not reliable in this catalog in such metal-poor stars, we use the GSP-spec calibrated bulk metallicity and $\alpha$-element abundances \citep{Palicio2026,Heiter2026}. This method produces broadly consistent abundances with $\abnd{M}{H} = -1.85 \pm 0.14$, $\abnd{\alpha}{M} = +0.56 \pm 0.09$, and $\abnd{(C+N)}{M} = -0.14 \pm 0.09$. The conclusions compared to the rest of the population remain unchanged from above.

\section{The formation time of BH15}\label{sec:ages}

In this Section, we examine the formation time of \gaia BH15. The companion to \gaia BH15 is a $0.8\pm0.1 \msun$ giant star with an absolute $G$-band magnitude of $M_G = 0.72$ \citep{GaiaCollaboration2026_DR4_BHs}. The fact that the companion is both low-mass and on the giant branch immediately constrains the age of the system to be extremely old. We use MIST v2.5 to retrieve evolutionary tracks for stars with initial masses $0.8$--$0.85\msun$, each with 
$\abnd{Fe}{H} \approx -1.6$ and $\abnd{\alpha}{Fe} \approx 0.2$ \citep{Dotter+2016,Choi+2016:2016ApJ...823..102C, Dotter+2026:2026ApJS..283...64D, Bauer+2026:2026ApJS..283...41B}. We match the giant branch phase of the tracks to the observed surface gravity and effective temperature of \gaia BH15's companion and find that the closest fit is a star with an initial mass of ${\sim}0.82 \msun$, giving it an age of ${\sim}11.5 \unit{Gyr}$.

Any binary interactions with \gaia BH15's progenitor are only likely to cause an \textit{underestimation} of the companion's age. It is worth noting that \gaia BH systems can be formed without any mass transfer between the stars \citep[e.g.,][]{El-Badry+2024:2024OJAp....7E..38E_BH3_formation}, thus leaving the age estimate unbiased. However, even assuming interaction occurred (and assuming the mass transfer is stable; \citealt{Olejak+2026:2026ApJ..1006...13O}) it would likely only make the system appear \textit{younger} than it is. If a star accretes mass, its final mass is inflated relative to its birth mass (modulo any losses to stellar winds), and thus it would have spent a portion of its life evolving more slowly prior to the accretion. Regardless, in the case of the BH15 system, the companion's pre-main-sequence lifetime is ${\sim} 28 \unit{Myr}$, which is significantly longer than the main sequence lifetime of the progenitor of a $37 \msun$ BH ($\lesssim 5 \unit{Myr}$). As such, any accretion onto the companion would have occurred before it initiated fusion, thus having no biasing effect on the inferred age.

%

We therefore find that \gaia BH15 and its companion are at least $11.5 \unit{Gyr}$ old.

\section{Summary and Conclusions}\label{sec:conclusions}

We have investigated the origin of \gaia BH15, the most massive dormant BH detected to date. To do so, we analysed its Galactic orbit and its measurable surface element abundance ratios, and contrasted it with known accreted and \textit{in situ} populations. Overall, our findings show that BH15 is on a tightly bound ($r_{\rm apo}\approx5.5$ kpc), highly eccentric ($e\approx0.9$), low-energy radial orbit ($E\approx-1.72\times10^5 \unit{km^2}{s^{-2}}$; $L_z/L_{\odot}\approx-0.05$), and shows an element abundance pattern typical of primordial proto-Galaxy populations with [M/H] $\approx-1.6$, [$\alpha$/M] $\approx0.34$, and [(C+N)/M] $\approx 0.0$ (see Table~\ref{tab:bh15-summary}).
We have estimated an age of this system based on the present day properties of the BH's giant companion using MIST evolution tracks. This analysis yields an age of at least $11.5$ Gyr old, which suggests an association with some of the earliest building blocks of the Milky Way. Our chemical-dynamical-temporal comparison of BH15 with known accreted and \is populations suggests it most likely forms part of the oldest stellar populations formed in the Milky Way proper, and thus part of the \is proto-Galaxy.

The association of BH15 with a primordial population that was most likely formed with the oldest \is Milky Way populations provides an interesting insight into the formation timescales and environments of stellar-mass black holes in the early stages of the Milky Way's formation. In the future, it will be interesting to follow up BH15's stellar companion with high-resolution spectroscopy to characterise the chemical make-up of this intriguing system in more detail. Moreover, though we have focused on one particularly exceptional BH from the latest DR4 detections, it would be beneficial to conduct a wider orbital-chemical analysis of all the \gaia-identified BHs, which will be addressed in an upcoming work \citep{wagg_dr4_bh_all_orbits}.

\begin{acknowledgements}
    We thank Carrie Fillion, Shaunak Modak, Katie Breivik, Aditya Vijaykumar, Konstantin Leyde, Andy Tzanidakis, and Francisca Chabour Barra for useful discussions related to this work. TW thanks Amy Secunda for her help in ensuring TW's attendance of the Gaia DR4 release event. TW also thanks Emily O'Connor for her assistance in aiding the quick preparation of this analysis after the release of DR4. DH is supported by the UKRI Science and Technology Facilities Council under project 101148371 as a Marie Skłodowska-Curie Research Fellowship.
    
    This project was developed in part at the 2026 Gaia Relay in New York City, hosted by the Center for Computational Astrophysics of the Flatiron Institute. This work used computing resources and data services provided by the Flatiron Institute, including the Gaia DR4 mirror and computing infrastructure supported by the Scientific Computing Core at the Flatiron Institute, a division of the Simons Foundation.
    
    This work has made use of data from the European Space Agency (ESA) mission
    {\it Gaia} (\url{https://www.cosmos.esa.int/gaia}), processed by the {\it Gaia} Data Processing and Analysis Consortium (DPAC, \url{https://www.cosmos.esa.int/web/gaia/dpac/consortium}). Funding for the DPAC has been provided by national institutions, in particular the institutions participating in the {\it Gaia} Multilateral Agreement.
    
    Funding for the Sloan Digital Sky Survey V has been provided by the Alfred P. Sloan Foundation, the Heising-Simons Foundation, the National Science Foundation, and the Participating Institutions. SDSS acknowledges support and resources from the Center for High-Performance Computing at the University of Utah. SDSS telescopes are located at Apache Point Observatory, funded by the Astrophysical Research Consortium and operated by New Mexico State University, and at Las Campanas Observatory, operated by the Carnegie Institution for Science. The SDSS web site is \url{www.sdss.org}.
    
    SDSS is managed by the Astrophysical Research Consortium for the Participating Institutions of the SDSS Collaboration, including the Carnegie Institution for Science, Chilean National Time Allocation Committee (CNTAC) ratified researchers, Caltech, the Gotham Participation Group, Harvard University, Heidelberg University, The Flatiron Institute, The Johns Hopkins University, L'Ecole polytechnique f\'{e}d\'{e}rale de Lausanne (EPFL), Leibniz-Institut f\"{u}r Astrophysik Potsdam (AIP), Max-Planck-Institut f\"{u}r Astronomie (MPIA Heidelberg), Max-Planck-Institut f\"{u}r Extraterrestrische Physik (MPE), Nanjing University, National Astronomical Observatories of China (NAOC), New Mexico State University, The Ohio State University, Pennsylvania State University, Smithsonian Astrophysical Observatory, Space Telescope Science Institute (STScI), the Stellar Astrophysics Participation Group, Universidad Nacional Aut\'{o}noma de M\'{e}xico, University of Arizona, University of Colorado Boulder, University of Illinois at Urbana-Champaign, University of Toronto, University of Utah, University of Virginia, Yale University, and Yunnan University.  
\end{acknowledgements}

\software{This work made use of the following software packages: \texttt{astropy} \citep{astropy:2013,astropy:2018,astropy:2022,astropy_24340642}, \texttt{matplotlib} \citep{Hunter:2007}, \texttt{numpy} \citep{numpy}, \texttt{pandas} \citep{mckinney-proc-scipy-2010,pandas_17229934}, \texttt{python} \citep{python}, \texttt{scipy} \citep{2020SciPy-NMeth,scipy_22051554}, \texttt{Cython} \citep{cython:2011}, \texttt{gala} \citep{gala_JOSS,gala_23003195}, \texttt{pyia} \citep{pyia:v2}.
Software citation information aggregated using \texttt{\href{https://flatironinstitute.github.io/software-citation-station/}{The Software Citation Station}} \citep{software-citation-station-paper,software-citation-station-zenodo}.}

\disclosure{We used Claude Opus 5.5 to review the text of this draft and suggest corrections to grammar and spelling, but not to generate text. We also used it to help in the development of the software pipeline used in the paper.}

\bibliographystyle{aasjournal}
\bibliography{bibs/paper, bibs/software, bibs/apogee}{}





\end{document}

%% file: tables/bh-15.tex
\begin{tabular}{lcl}
\hline\hline
Quantity & Value & Unit \\
\hline
\multicolumn{3}{l}{\textit{Galactocentric positions}} \\
$x$ & $-5.63 \pm 0.13$ & kpc \\
$y$ & $0.56 \pm 0.03$ & kpc \\
$z$ & $0.123 \pm 0.005$ & kpc \\
\hline
\multicolumn{3}{l}{\textit{Galactocentric velocities}} \\
$v_\phi$ & $22.4 \pm 12.3$ & km s$^{-1}$ \\
$v_R$ & $12.7 \pm 4.2$ & km s$^{-1}$ \\
$v_z$ & $-56.6 \pm 3.1$ & km s$^{-1}$ \\
\hline
\multicolumn{3}{l}{\textit{Energy and angular momentum}} \\
$E$ & $-1.723 \pm 0.007$ & $10^5$ km$^2$ s$^{-2}$ \\
$L_z$ & $125 \pm 66$ & kpc km s$^{-1}$ \\
\hline
\multicolumn{3}{l}{\textit{Orbits and actions}} \\
$e$ & $0.87 \pm 0.05$ &  \\
$z_{\rm max}$ & $1.0 \pm 0.9$ & kpc \\
$J_R$ & $364.5 \pm 37.3$ & kpc km s$^{-1}$ \\
$J_\phi$ & $125.4 \pm 66.1$ & kpc km s$^{-1}$ \\
$J_z$ & $27.4 \pm 33.6$ & kpc km s$^{-1}$ \\
\hline
\multicolumn{3}{l}{\textit{Companion labels}} \\
$T_{\rm eff}$ & $4402 \pm 47$ & K \\
$\log{g}$ & $0.83 \pm 0.12$ \\
$\abnd{M}{H}$ & $-1.625 \pm 0.11$ \\
$\abnd{\alpha}{M}$ & $+0.34 \pm 0.02$ \\
$\abnd{C}{M}$ & $-0.44 \pm 0.06$ &  \\
$\abnd{N}{M}$ & $+0.55 \pm 0.09$ &  \\
$\abnd{(C+N)}{M}$ & $0.00 \pm 0.06$&  \\
\hline
\end{tabular}

%% file: bibs/apogee.bib
@ARTICLE{Majewski+2017:2017AJ....154...94M,
       author = {{Majewski}, Steven R. and {Schiavon}, Ricardo P. and {Frinchaboy}, Peter M. and {Allende Prieto}, Carlos and {Barkhouser}, Robert and {Bizyaev}, Dmitry and {Blank}, Basil and {Brunner}, Sophia and {Burton}, Adam and {Carrera}, Ricardo and {Chojnowski}, S. Drew and {Cunha}, K{\'a}tia and {Epstein}, Courtney and {Fitzgerald}, Greg and {Garc{\'\i}a P{\'e}rez}, Ana E. and {Hearty}, Fred R. and {Henderson}, Chuck and {Holtzman}, Jon A. and {Johnson}, Jennifer A. and {Lam}, Charles R. and {Lawler}, James E. and {Maseman}, Paul and {M{\'e}sz{\'a}ros}, Szabolcs and {Nelson}, Matthew and {Nguyen}, Duy Coung and {Nidever}, David L. and {Pinsonneault}, Marc and {Shetrone}, Matthew and {Smee}, Stephen and {Smith}, Verne V. and {Stolberg}, Todd and {Skrutskie}, Michael F. and {Walker}, Eric and {Wilson}, John C. and {Zasowski}, Gail and {Anders}, Friedrich and {Basu}, Sarbani and {Beland}, Stephane and {Blanton}, Michael R. and {Bovy}, Jo and {Brownstein}, Joel R. and {Carlberg}, Joleen and {Chaplin}, William and {Chiappini}, Cristina and {Eisenstein}, Daniel J. and {Elsworth}, Yvonne and {Feuillet}, Diane and {Fleming}, Scott W. and {Galbraith-Frew}, Jessica and {Garc{\'\i}a}, Rafael A. and {Garc{\'\i}a-Hern{\'a}ndez}, D. An{\'\i}bal and {Gillespie}, Bruce A. and {Girardi}, L{\'e}o and {Gunn}, James E. and {Hasselquist}, Sten and {Hayden}, Michael R. and {Hekker}, Saskia and {Ivans}, Inese and {Kinemuchi}, Karen and {Klaene}, Mark and {Mahadevan}, Suvrath and {Mathur}, Savita and {Mosser}, Beno{\^\i}t and {Muna}, Demitri and {Munn}, Jeffrey A. and {Nichol}, Robert C. and {O'Connell}, Robert W. and {Parejko}, John K. and {Robin}, A.~C. and {Rocha-Pinto}, Helio and {Schultheis}, Matthias and {Serenelli}, Aldo M. and {Shane}, Neville and {Silva Aguirre}, Victor and {Sobeck}, Jennifer S. and {Thompson}, Benjamin and {Troup}, Nicholas W. and {Weinberg}, David H. and {Zamora}, Olga},
        title = "{The Apache Point Observatory Galactic Evolution Experiment (APOGEE)}",
      journal = {\aj},
         year = 2017,
        month = sep,
       volume = {154},
       number = {3},
          eid = {94},
        pages = {94},
          doi = {10.3847/1538-3881/aa784d},
archivePrefix = {arXiv},
       eprint = {1509.05420},
 primaryClass = {astro-ph.IM},
       adsurl = {https://ui.adsabs.harvard.edu/abs/2017AJ....154...94M}
}

@ARTICLE{Wilson+2019:2019PASP..131e5001W,
       author = {{Wilson}, J.~C. and {Hearty}, F.~R. and {Skrutskie}, M.~F. and {Majewski}, S.~R. and {Holtzman}, J.~A. and {Eisenstein}, D. and {Gunn}, J. and {Blank}, B. and {Henderson}, C. and {Smee}, S. and {Nelson}, M. and {Nidever}, D. and {Arns}, J. and {Barkhouser}, R. and {Barr}, J. and {Beland}, S. and {Bershady}, M.~A. and {Blanton}, M.~R. and {Brunner}, S. and {Burton}, A. and {Carey}, L. and {Carr}, M. and {Colque}, J.~P. and {Crane}, J. and {Damke}, G.~J. and {Davidson}, Jr., J.~W. and {Dean}, J. and {Di Mille}, F. and {Don}, K.~W. and {Ebelke}, G. and {Evans}, M. and {Fitzgerald}, G. and {Gillespie}, B. and {Hall}, M. and {Harding}, A. and {Harding}, P. and {Hammond}, R. and {Hancock}, D. and {Harrison}, C. and {Hope}, S. and {Horne}, T. and {Karakla}, J. and {Lam}, C. and {Leger}, F. and {MacDonald}, N. and {Maseman}, P. and {Matsunari}, J. and {Melton}, S. and {Mitcheltree}, T. and {O'Brien}, T. and {O'Connell}, R.~W. and {Patten}, A. and {Richardson}, W. and {Rieke}, G. and {Rieke}, M. and {Roman-Lopes}, A. and {Schiavon}, R.~P. and {Sobeck}, J.~S. and {Stolberg}, T. and {Stoll}, R. and {Tembe}, M. and {Trujillo}, J.~D. and {Uomoto}, A. and {Vernieri}, M. and {Walker}, E. and {Weinberg}, D.~H. and {Young}, E. and {Anthony-Brumfield}, B. and {Bizyaev}, D. and {Breslauer}, B. and {De Lee}, N. and {Downey}, J. and {Halverson}, S. and {Huehnerhoff}, J. and {Klaene}, M. and {Leon}, E. and {Long}, D. and {Mahadevan}, S. and {Malanushenko}, E. and {Nguyen}, D.~C. and {Owen}, R. and {S{\'a}nchez-Gallego}, J.~R. and {Sayres}, C. and {Shane}, N. and {Shectman}, S.~A. and {Shetrone}, M. and {Skinner}, D. and {Stauffer}, F. and {Zhao}, B.},
        title = "{The Apache Point Observatory Galactic Evolution Experiment (APOGEE) Spectrographs}",
      journal = {\pasp},
         year = 2019,
        month = may,
       volume = {131},
       number = {999},
        pages = {055001},
          doi = {10.1088/1538-3873/ab0075},
archivePrefix = {arXiv},
       eprint = {1902.00928},
 primaryClass = {astro-ph.IM},
       adsurl = {https://ui.adsabs.harvard.edu/abs/2019PASP..131e5001W}
}

@ARTICLE{GarciaPerez+2016:2016AJ....151..144G,
       author = {{Garc{\'\i}a P{\'e}rez}, Ana E. and {Allende Prieto}, Carlos and {Holtzman}, Jon A. and {Shetrone}, Matthew and {M{\'e}sz{\'a}ros}, Szabolcs and {Bizyaev}, Dmitry and {Carrera}, Ricardo and {Cunha}, Katia and {Garc{\'\i}a-Hern{\'a}ndez}, D.~A. and {Johnson}, Jennifer A. and {Majewski}, Steven R. and {Nidever}, David L. and {Schiavon}, Ricardo P. and {Shane}, Neville and {Smith}, Verne V. and {Sobeck}, Jennifer and {Troup}, Nicholas and {Zamora}, Olga and {Weinberg}, David H. and {Bovy}, Jo and {Eisenstein}, Daniel J. and {Feuillet}, Diane and {Frinchaboy}, Peter M. and {Hayden}, Michael R. and {Hearty}, Fred R. and {Nguyen}, Duy C. and {O'Connell}, Robert W. and {Pinsonneault}, Marc H. and {Wilson}, John C. and {Zasowski}, Gail},
        title = "{ASPCAP: The APOGEE Stellar Parameter and Chemical Abundances Pipeline}",
      journal = {\aj},
         year = 2016,
        month = jun,
       volume = {151},
       number = {6},
          eid = {144},
        pages = {144},
          doi = {10.3847/0004-6256/151/6/144},
archivePrefix = {arXiv},
       eprint = {1510.07635},
 primaryClass = {astro-ph.SR},
       adsurl = {https://ui.adsabs.harvard.edu/abs/2016AJ....151..144G}
}

@ARTICLE{Weinberg+2019:2019ApJ...874..102W,
       author = {{Weinberg}, David H. and {Holtzman}, Jon A. and {Hasselquist}, Sten and {Bird}, Jonathan C. and {Johnson}, Jennifer A. and {Shetrone}, Matthew and {Sobeck}, Jennifer and {Allende Prieto}, Carlos and {Bizyaev}, Dmitry and {Carrera}, Ricardo and {Cohen}, Roger E. and {Cunha}, Katia and {Ebelke}, Garrett and {Fernandez-Trincado}, J.~G. and {Garc{\'\i}a-Hern{\'a}ndez}, D.~A. and {Hayes}, Christian R. and {J{\"o}nsson}, Henrik and {Lane}, Richard R. and {Majewski}, Steven R. and {Malanushenko}, Viktor and {M{\'e}sz{\'a}ros}, Szabolcs and {Nidever}, David L. and {Nitschelm}, Christian and {Pan}, Kaike and {Rix}, Hans-Walter and {Rybizki}, Jan and {Schiavon}, Ricardo P. and {Schneider}, Donald P. and {Wilson}, John C. and {Zamora}, Olga},
        title = "{Chemical Cartography with APOGEE: Multi-element Abundance Ratios}",
      journal = {\apj},
         year = 2019,
        month = mar,
       volume = {874},
       number = {1},
          eid = {102},
        pages = {102},
          doi = {10.3847/1538-4357/ab07c7},
archivePrefix = {arXiv},
       eprint = {1810.12325},
 primaryClass = {astro-ph.GA},
       adsurl = {https://ui.adsabs.harvard.edu/abs/2019ApJ...874..102W}
}

@ARTICLE{SDSSCollaboration+2026:2026ApJS..285....9S,
       author = {{SDSS Collaboration} and {Aghakhanloo}, Mojgan and {Aird}, James and {Almeida}, Andr{\'e}s and {Amrita}, Singh and {Anders}, Friedrich and {Anderson}, Scott F. and {Arseneau}, Stefan and {Gonz{\'a}lez {\'A}vila}, Consuelo and {Aviram}, Shir and {Aydar}, Catarina and {Badenes}, Carles and {Barrera-Ballesteros}, Jorge K. and {Bauer}, Franz E. and {Behmard}, Aida and {Berg}, Michelle and {Besser}, F. and {Moni Bidin}, Christian and {Bizyaev}, Dmitry and {Blanc}, Guillermo and {Blanton}, Michael R. and {Bovy}, Jo and {Brandt}, William Nielsen and {Brownstein}, Joel R. and {Buchner}, Johannes and {Bulbul}, Esra and {Burchett}, Joseph N. and {Carigi}, Leticia and {Carlberg}, Joleen K. and {Casey}, Andrew R. and {Chakraborty}, Priyanka and {Chanam{\'e}}, Julio and {Chandra}, Vedant and {Chiappini}, Cristina and {Chilingarian}, Igor and {Comparat}, Johan and {Covey}, Kevin and {Crumpler}, Nicole and {Cunha}, Katia and {D'Onghia}, Elena and {Dai}, Xinyu and {Darling}, Jeremy and {Davis}, Megan and {De Lee}, Nathan and {Deacon}, Niall and {M{\'e}ndez Delgado}, Jos{\'e} Eduardo and {Demasi}, Sebastian and {Demianenko}, Mariia and {Demke}, Delvin and {Donor}, John and {Drory}, Niv and {Villa Durango}, Monica Alejandra and {Dwelly}, Tom and {Egorov}, Oleg and {Egorova}, Evgeniya and {El-Badry}, Kareem and {Eracleous}, Mike and {Fan}, Xiaohui and {Farr}, Emily and {Finkbeiner}, Douglas P. and {Fries}, Logan and {Frinchaboy}, Peter and {Gentile Fusillo}, Nicola Pietro and {Serrano F{\'e}lix}, Luis Daniel and {G{\"a}nsicke}, Boris T. and {Galligan}, Emma and {Garc{\'\i}a}, Pablo and {Gelfand}, Joseph and {Grabowski}, Katie and {Grebel}, Eva and {Green}, Paul J. and {Greve}, Hannah and {Grier}, Catherine and {Griffith}, Emily J. and {Guetzoyan}, Paloma and {Gupta}, Pramod and {Hackshaw}, Zoe and {Hall}, Patrick B. and {Hawkins}, Keith and {Heged{\H{u}}s}, Viola and {Hekker}, Saskia and {Herbst}, T.~M. and {Hermes}, J.~J. and {Hern{\'a}ndez-Garc{\'\i}a}, Lorena and {Hiremath}, Pranavi and {Hogg}, David W. and {Holtzman}, Jon and {Horne}, Keith and {Horta}, Danny and {Huang}, Yang and {Hutchinson}, Brian and {H{\"a}berle}, Maximilian and {Ibarra-Medel}, Hector Javier and {Ji}, Alexander P. and {Jofre}, Paula and {Johnson}, James W. and {Johnson}, Jennifer and {Johnston}, Evelyn J. and {Kaldor}, Mary and {Katkov}, Ivan and {Khalatyan}, Arman and {Khoperskov}, Sergey and {Klessen}, Ralf and {Kluge}, Matthias and {Koekemoer}, Anton M. and {Kollmeier}, Juna A. and {Kounkel}, Marina and {Kreckel}, Kathryn and {Krishnarao}, Dhanesh and {Krumpe}, Mirko and {Lacerna}, Ivan and {Laporte}, Chervin and {L{\'e}pine}, S{\'e}bastien and {Li}, Jing and {Liang}, Fu-Heng and {Limberg}, Guilherme and {Liu}, Xin and {Loebman}, Sarah and {Long}, Knox and {Lu}, Yuxi(Lucy) and {Lucey}, Madeline and {Lugo-Aranda}, Alejandra Z. and {Mart{\'\i}nez-Aldama}, Mary Loli and {McKinnon}, Kevin A. and {Medan}, Ilija and {Merloni}, Andrea and {Morrison}, Sean and {Myers}, Natalie and {M{\'e}sz{\'a}ros}, Szabolcs and {M{\"u}ller-Horn}, Johanna and {Nepal}, Samir and {Ness}, Melissa and {Nidever}, David and {Nitschelm}, Christian and {Oravetz}, Audrey and {Otto}, Jonah and {Adamane Pallathadka}, Gautham and {Pan}, Kaike and {P{\'e}rez Paolino}, Facundo and {Negrete Pe{\~n}aloza}, Castalia Alenka and {Pinsonneault}, Marc and {Taghizadeh-Popp}, Manuchehr and {Price-Whelan}, Adrian and {Pulatova}, Nadiia and {Queiroz}, A.~B.~A. and {Raddick}, Jordan and {Rankine}, Amy L. and {Rix}, Hans-Walter and {Rom{\'a}n-Z{\'u}{\~n}iga}, Carlos G. and {Fern{\'a}ndez Rosso}, Daniela and {Runnoe}, Jessie and {Saad}, Serat Mahmud and {Salvato}, Mara and {Sanchez}, Sebastian F. and {Sattler}, Natascha and {Saydjari}, Andrew K. and {Sayres}, Conor and {Schlaufman}, Kevin C. and {Schneider}, Donald P. and {Schwope}, Axel and {Seaton}, Lucas M. and {Seeburger}, Rhys and {Serna}, Javier and {Sharma}, Sanjib and {Shen}, Yue and {Sinha}, Amaya and {Sizemore}, Logan and {Sniegowska}, Marzena and {Song}, Ying-Yi and {Souto}, Diogo and {Stassun}, Keivan G. and {Steinmetz}, Matthias and {Stone}, Zachary and {Stone-Martinez}, Alexander and {Stringfellow}, Guy S. and {Mata S{\'a}nchez}, Aurora and {S{\'a}nchez-Gallego}, Jos{\'e} and {Tan}, Jonathan C. and {Tayar}, Jamie and {Thai}, Riley and {Thakar}, Ani and {Thibodeaux}, Pierre and {Ting}, Yuan-Sen and {Tkachenko}, Andrew and {Trakhtenbrot}, Benny and {Fern{\'a}ndez-Trincado}, Jos{\'e} G. and {Troup}, Nicholas and {Trump}, Jonathan R. and {Ulloa}, Natalie and {Van Der Marel}, Roeland P. and {Vera}, Pablo and {Villanova}, Sandro and {Villase{\~n}or}, Jaime I. and {Wang}, Ji and {Way}, Zachary and {Weijmans}, Anne-Marie and {Wheeler}, Adam and {Wilson}, John C. and {Wofford}, Aida and {Wong}, Tony},
        title = "{The Nineteenth Data Release of the Sloan Digital Sky Survey}",
      journal = {\apjs},
         year = 2026,
        month = jul,
       volume = {285},
       number = {1},
          eid = {9},
        pages = {9},
          doi = {10.3847/1538-4365/ae4697},
archivePrefix = {arXiv},
       eprint = {2507.07093},
 primaryClass = {astro-ph.GA},
       adsurl = {https://scixplorer.org/abs/2026ApJS..285....9S}
}


%% file: bibs/paper.bib
@ARTICLE{Kane:2025,
       author = {{Kane}, Sarah G. and {Belokurov}, Vasily and {Cranmer}, Miles and {Monty}, Stephanie and {Zhang}, Hanyuan and {Ardern-Arentsen}, Anke},
        title = "{The ones that got away: chemical tagging of globular cluster-origin stars with Gaia BP/RP spectra}",
      journal = {\mnras},
         year = 2025,
        month = jan,
       volume = {536},
       number = {3},
        pages = {2507-2524},
          doi = {10.1093/mnras/stae2689},
archivePrefix = {arXiv},
       eprint = {2409.00197},
 primaryClass = {astro-ph.GA},
       adsurl = {https://scixplorer.org/abs/2025MNRAS.536.2507K}
}

@ARTICLE{ArdernArentsen:2025,
       author = {{Ardern-Arentsen}, Anke and {Kane}, Sarah G. and {Belokurov}, Vasily and {Matsuno}, Tadafumi and {Montelius}, Martin and {Monty}, Stephanie and {Sanders}, Jason L.},
        title = "{Predicting metallicities and carbon abundances from Gaia XP spectra for (carbon-enhanced) metal-poor stars}",
      journal = {\mnras},
         year = 2025,
        month = feb,
       volume = {537},
       number = {2},
        pages = {1984-2002},
          doi = {10.1093/mnras/staf096},
archivePrefix = {arXiv},
       eprint = {2410.11077},
 primaryClass = {astro-ph.SR},
       adsurl = {https://scixplorer.org/abs/2025MNRAS.537.1984A}
}

@ARTICLE{Chen:2016,
       author = {{Chen}, Tianqi and {Guestrin}, Carlos},
        title = "{XGBoost: A Scalable Tree Boosting System}",
      journal = {arXiv e-prints},
         year = 2016,
        month = mar,
          eid = {arXiv:1603.02754},
        pages = {arXiv:1603.02754},
          doi = {10.48550/arXiv.1603.02754},
archivePrefix = {arXiv},
       eprint = {1603.02754},
 primaryClass = {cs.LG},
       adsurl = {https://scixplorer.org/abs/2016arXiv160302754C}
}

@ARTICLE{Hawkins2015,
       author = {{Hawkins}, K. and {Jofr{\'e}}, P. and {Masseron}, T. and {Gilmore}, G.},
        title = "{Using chemical tagging to redefine the interface of the Galactic disc and halo}",
      journal = {\mnras},
         year = 2015,
        month = oct,
       volume = {453},
       number = {1},
        pages = {758-774},
          doi = {10.1093/mnras/stv1586},
archivePrefix = {arXiv},
       eprint = {1507.03604},
 primaryClass = {astro-ph.GA},
       adsurl = {https://scixplorer.org/abs/2015MNRAS.453..758H}
}

@ARTICLE{Kraken2020,
       author = {{Kruijssen}, J.~M. Diederik and {Pfeffer}, Joel L. and {Chevance}, M{\'e}lanie and {Bonaca}, Ana and {Trujillo-Gomez}, Sebastian and {Bastian}, Nate and {Reina-Campos}, Marta and {Crain}, Robert A. and {Hughes}, Meghan E.},
        title = "{Kraken reveals itself - the merger history of the Milky Way reconstructed with the E-MOSAICS simulations}",
      journal = {\mnras},
         year = 2020,
        month = oct,
       volume = {498},
       number = {2},
        pages = {2472-2491},
          doi = {10.1093/mnras/staa2452},
archivePrefix = {arXiv},
       eprint = {2003.01119},
 primaryClass = {astro-ph.GA},
       adsurl = {https://scixplorer.org/abs/2020MNRAS.498.2472K}
}

@ARTICLE{Massari2019,
       author = {{Massari}, D. and {Koppelman}, H.~H. and {Helmi}, A.},
        title = "{Origin of the system of globular clusters in the Milky Way}",
      journal = {\aap},
         year = 2019,
        month = oct,
       volume = {630},
          eid = {L4},
        pages = {L4},
          doi = {10.1051/0004-6361/201936135},
archivePrefix = {arXiv},
       eprint = {1906.08271},
 primaryClass = {astro-ph.GA},
       adsurl = {https://scixplorer.org/abs/2019A&A...630L...4M}
}

@ARTICLE{Massari2026,
       author = {{Massari}, Davide and {Zerbinati}, Chiara and {Fanelli}, Cristiano and {Helmi}, Amina and {Ceccarelli}, Edoardo and {Aguado-Agelet}, Fernando and {Cassisi}, Santi and {Wempe}, Ewoud and {Monelli}, Matteo and {Bellini}, Andrea and et al.},
        title = "{Evidence of a massive accretion event 1.8 billion years before the Gaia-Sausage-Enceladus merger}",
      journal = {Nature Astronomy},
         year = 2026,
        month = oct,
       volume = {10},
        pages = {1570-1577},
          doi = {10.1038/s41550-026-02931-5},
archivePrefix = {arXiv},
       eprint = {2601.18896},
 primaryClass = {astro-ph.GA},
       adsurl = {https://scixplorer.org/abs/2026NatAs..10.1570M}
}

@ARTICLE{Horta2025_proto,
       author = {{Horta}, Danny and {Schiavon}, Ricardo P.},
        title = "{Modelling the density and mass of the Milky Way's proto-galaxy components with APOGEE-Gaia}",
      journal = {\mnras},
         year = 2025,
        month = mar,
       volume = {537},
       number = {4},
        pages = {3730-3745},
          doi = {10.1093/mnras/staf256},
archivePrefix = {arXiv},
       eprint = {2410.16374},
 primaryClass = {astro-ph.GA},
       adsurl = {https://scixplorer.org/abs/2025MNRAS.537.3730H}
}

@ARTICLE{Donlon2023,
       author = {{Donlon}, Thomas and {Newberg}, Heidi Jo},
        title = "{A Swing of the Pendulum: The Chemodynamics of the Local Stellar Halo Indicate Contributions from Several Radial Merger Events}",
      journal = {\apj},
         year = 2023,
        month = feb,
       volume = {944},
       number = {2},
          eid = {169},
        pages = {169},
          doi = {10.3847/1538-4357/acb150},
archivePrefix = {arXiv},
       eprint = {2211.12576},
 primaryClass = {astro-ph.GA},
       adsurl = {https://scixplorer.org/abs/2023ApJ...944..169D}
}

@ARTICLE{Donlon2022,
       author = {{Donlon}, II, Thomas and {Newberg}, Heidi Jo and {Kim}, Bokyoung and {L{\'e}pine}, Sebastien},
        title = "{The Local Stellar Halo is Not Dominated by a Single Radial Merger Event}",
      journal = {\apjl},
         year = 2022,
        month = jun,
       volume = {932},
       number = {2},
          eid = {L16},
        pages = {L16},
          doi = {10.3847/2041-8213/ac7531},
archivePrefix = {arXiv},
       eprint = {2110.11465},
 primaryClass = {astro-ph.GA},
       adsurl = {https://scixplorer.org/abs/2022ApJ...932L..16D}
}

@ARTICLE{Horta2024,
       author = {{Horta}, Danny and {Lu}, Yuxi (Lucy) and {Ness}, Melissa K. and {Lisanti}, Mariangela and {Price-Whelan}, Adrian M.},
        title = "{Stellar Mergers or Truly Young? Intermediate-age Stars on Highly Radial Orbits in the Milky Way's Stellar Halo}",
      journal = {\apj},
         year = 2024,
        month = aug,
       volume = {971},
       number = {2},
          eid = {170},
        pages = {170},
          doi = {10.3847/1538-4357/ad58de},
archivePrefix = {arXiv},
       eprint = {2403.09777},
 primaryClass = {astro-ph.GA},
       adsurl = {https://scixplorer.org/abs/2024ApJ...971..170H}
}

@ARTICLE{Haywood2018,
       author = {{Haywood}, M. and {Di Matteo}, P. and {Lehnert}, M.~D. and {Snaith}, O. and {Khoperskov}, S. and {G{\'o}mez}, A.},
        title = "{In Disguise or Out of Reach: First Clues about In Situ and Accreted Stars in the Stellar Halo of the Milky Way from Gaia DR2}",
      journal = {\apj},
         year = 2018,
        month = aug,
       volume = {863},
       number = {2},
          eid = {113},
        pages = {113},
          doi = {10.3847/1538-4357/aad235},
archivePrefix = {arXiv},
       eprint = {1805.02617},
 primaryClass = {astro-ph.GA},
       adsurl = {https://scixplorer.org/abs/2018ApJ...863..113H}
}

@ARTICLE{Mackereth2019,
       author = {{Mackereth}, J. Ted and {Schiavon}, Ricardo P. and {Pfeffer}, Joel and {Hayes}, Christian R. and {Bovy}, Jo and {Anguiano}, Borja and {Allende Prieto}, Carlos and {Hasselquist}, Sten and {Holtzman}, Jon and {Johnson}, Jennifer A. and et al.},
        title = "{The origin of accreted stellar halo populations in the Milky Way using APOGEE, Gaia, and the EAGLE simulations}",
      journal = {\mnras},
         year = 2019,
        month = jan,
       volume = {482},
       number = {3},
        pages = {3426-3442},
          doi = {10.1093/mnras/sty2955},
archivePrefix = {arXiv},
       eprint = {1808.00968},
 primaryClass = {astro-ph.GA},
       adsurl = {https://scixplorer.org/abs/2019MNRAS.482.3426M}
}

@ARTICLE{Kurbatov2024,
       author = {{Kurbatov}, Evgeny P. and {Belokurov}, Vasily and {Koposov}, Sergey and {Kravtsov}, Andrey and {Davies}, Elliot Y. and {Brown}, Anthony G.~A. and {Cantat-Gaudin}, Tristan and {Castro-Ginard}, Alfred and {Casey}, Andrew R. and {Drimmel}, Ronald and {Fouesneau}, Morgan and {Khanna}, Shourya and {Rix}, Hans-Walter and {Wallace}, Alex},
        title = "{The realm of Aurora. Density distribution of metal-poor giants in the heart of the Galaxy}",
      journal = {arXiv},
         year = 2024,
        month = oct,
          eid = {arXiv:2410.22250},
        pages = {arXiv:2410.22250},
          doi = {10.48550/arXiv.2410.22250},
archivePrefix = {arXiv},
       eprint = {2410.22250},
 primaryClass = {astro-ph.GA},
       adsurl = {https://scixplorer.org/abs/2024arXiv241022250K}
}

@ARTICLE{Hayes2018,
       author = {{Hayes}, Christian R. and {Majewski}, Steven R. and {Shetrone}, Matthew and {Fern{\'a}ndez-Alvar}, Emma and {Allende Prieto}, Carlos and {Schuster}, William J. and {Carigi}, Leticia and {Cunha}, Katia and {Smith}, Verne V. and {Sobeck}, Jennifer and et al.},
        title = "{Disentangling the Galactic Halo with APOGEE. I. Chemical and Kinematical Investigation of Distinct Metal-poor Populations}",
      journal = {\apj},
         year = 2018,
        month = jan,
       volume = {852},
       number = {1},
          eid = {49},
        pages = {49},
          doi = {10.3847/1538-4357/aa9cec},
archivePrefix = {arXiv},
       eprint = {1711.05781},
 primaryClass = {astro-ph.GA},
       adsurl = {https://scixplorer.org/abs/2018ApJ...852...49H}
}

@article{Gala,
	title        = {{Gala: A Python package for galactic dynamics}},
	author       = {{Price-Whelan}, Adrian M.},
	year         = 2017,
	month        = oct,
	journal      = {The Journal of Open Source Software},
	publisher    = {The Open Journal},
	volume       = 2,
	number       = 18,
	pages        = 388,
	doi          = {10.21105/joss.00388},
	url          = {https://doi.org/10.21105%2Fjoss.00388},
	eid          = 388,
	adsurl       = {https://ui.adsabs.harvard.edu/abs/2017JOSS....2..388P}
}

@article{Dotter+2016,
	title        = {{MESA Isochrones and Stellar Tracks (MIST) 0: Methods for the Construction of Stellar Isochrones}},
	author       = {{Dotter}, Aaron},
	year         = 2016,
	month        = jan,
	journal      = {\apjs},
	volume       = 222,
	number       = 1,
	pages        = 8,
	doi          = {10.3847/0067-0049/222/1/8},
	eid          = 8,
	archiveprefix = {arXiv},
	eprint       = {1601.05144},
	primaryclass = {astro-ph.SR},
	adsurl       = {https://ui.adsabs.harvard.edu/abs/2016ApJS..222....8D}
}

@article{Eilers+2019:2019ApJ...871..120E,
	title        = {{The Circular Velocity Curve of the Milky Way from 5 to 25 kpc}},
	author       = {{Eilers}, Anna-Christina and {Hogg}, David W. and {Rix}, Hans-Walter and {Ness}, Melissa K.},
	year         = 2019,
	month        = jan,
	journal      = {\apj},
	volume       = 871,
	number       = 1,
	pages        = 120,
	doi          = {10.3847/1538-4357/aaf648},
	eid          = 120,
	archiveprefix = {arXiv},
	eprint       = {1810.09466},
	primaryclass = {astro-ph.GA},
	adsurl       = {https://ui.adsabs.harvard.edu/abs/2019ApJ...871..120E}
}

@article{Darragh-Ford+2023:2023ApJ...955...74D,
	title        = {{ESCARGOT: Mapping Vertical Phase Spiral Characteristics Throughout the Real and Simulated Milky Way}},
	author       = {{Darragh-Ford}, Elise and {Hunt}, Jason A.~S. and {Price-Whelan}, Adrian M. and {Johnston}, Kathryn V.},
	year         = 2023,
	month        = sep,
	journal      = {\apj},
	volume       = 955,
	number       = 1,
	pages        = 74,
	doi          = {10.3847/1538-4357/acf1fc},
	eid          = 74,
	archiveprefix = {arXiv},
	eprint       = {2302.09086},
	primaryclass = {astro-ph.GA},
	adsurl       = {https://ui.adsabs.harvard.edu/abs/2023ApJ...955...74D}
}

@article{Choi+2016:2016ApJ...823..102C,
	title        = {{Mesa Isochrones and Stellar Tracks (MIST). I. Solar-scaled Models}},
	author       = {{Choi}, Jieun and {Dotter}, Aaron and {Conroy}, Charlie and {Cantiello}, Matteo and {Paxton}, Bill and {Johnson}, Benjamin D.},
	year         = 2016,
	month        = jun,
	journal      = {\apj},
	volume       = 823,
	number       = 2,
	pages        = 102,
	doi          = {10.3847/0004-637X/823/2/102},
	eid          = 102,
	archiveprefix = {arXiv},
	eprint       = {1604.08592},
	primaryclass = {astro-ph.SR},
	adsurl       = {https://ui.adsabs.harvard.edu/abs/2016ApJ...823..102C}
}

@article{Chawla+2022:2022ApJ...931..107C,
	title        = {{Gaia May Detect Hundreds of Well-characterized Stellar Black Holes}},
	author       = {{Chawla}, Chirag and {Chatterjee}, Sourav and {Breivik}, Katelyn and {Moorthy}, Chaithanya Krishna and {Andrews}, Jeff J. and {Sanderson}, Robyn E.},
	year         = 2022,
	month        = jun,
	journal      = {\apj},
	volume       = 931,
	number       = 2,
	pages        = 107,
	doi          = {10.3847/1538-4357/ac60a5},
	eid          = 107,
	archiveprefix = {arXiv},
	eprint       = {2110.05979},
	primaryclass = {astro-ph.GA},
	adsurl       = {https://ui.adsabs.harvard.edu/abs/2022ApJ...931..107C}
}

@article{dopri,
	title        = {A family of embedded Runge-Kutta formulae},
	author       = {J.R. Dormand and P.J. Prince},
	year         = 1980,
	journal      = {Journal of Computational and Applied Mathematics},
	volume       = 6,
	number       = 1,
	pages        = {19--26},
	doi          = {https://doi.org/10.1016/0771-050X(80)90013-3},
	issn         = {0377-0427},
	url          = {https://www.sciencedirect.com/science/article/pii/0771050X80900133}
}

@preamble{ {\providecommand{\noopsort}[1]{}} }

@article{Majewski+2017,
	title        = {{The Apache Point Observatory Galactic Evolution Experiment (APOGEE)}},
	author       = {{Majewski}, Steven R. and {Schiavon}, Ricardo P. and {Frinchaboy}, Peter M. and {Allende Prieto}, Carlos and {Barkhouser}, Robert and et al.},
	year         = 2017,
	month        = sep,
	journal      = {\aj},
	volume       = 154,
	number       = 3,
	pages        = 94,
	doi          = {10.3847/1538-3881/aa784d},
	eid          = 94,
	archiveprefix = {arXiv},
	eprint       = {1509.05420},
	primaryclass = {astro-ph.IM},
	adsurl       = {https://ui.adsabs.harvard.edu/abs/2017AJ....154...94M}
}

@article{Corral-Santana+2016,
	title        = {{BlackCAT: A catalogue of stellar-mass black holes in X-ray transients}},
	author       = {{Corral-Santana}, J.~M. and {Casares}, J. and {Mu{\~n}oz-Darias}, T. and {Bauer}, F.~E. and {Mart{\'\i}nez-Pais}, I.~G. and et al.},
	year         = 2016,
	month        = mar,
	journal      = {\aap},
	volume       = 587,
	pages        = {A61},
	doi          = {10.1051/0004-6361/201527130},
	eid          = {A61},
	archiveprefix = {arXiv},
	eprint       = {1510.08869},
	primaryclass = {astro-ph.HE},
	adsurl       = {https://ui.adsabs.harvard.edu/abs/2016A&A...587A..61C}
}

@article{El-Badry+2023:2023MNRAS.518.1057E_GaiaBH1,
	title        = {{A Sun-like star orbiting a black hole}},
	author       = {{El-Badry}, Kareem and {Rix}, Hans-Walter and {Quataert}, Eliot and {Howard}, Andrew W. and {Isaacson}, Howard and {Fuller}, Jim and {Hawkins}, Keith and {Breivik}, Katelyn and {Wong}, Kaze W.~K. and {Rodriguez}, Antonio C. and {Conroy}, Charlie and {Shahaf}, Sahar and {Mazeh}, Tsevi and {Arenou}, Fr{\'e}d{\'e}ric and {Burdge}, Kevin B. and {Bashi}, Dolev and {Faigler}, Simchon and {Weisz}, Daniel R. and {Seeburger}, Rhys and {Almada Monter}, Silvia and {Wojno}, Jennifer},
	year         = 2023,
	month        = jan,
	journal      = {\mnras},
	volume       = 518,
	number       = 1,
	pages        = {1057--1085},
	doi          = {10.1093/mnras/stac3140},
	archiveprefix = {arXiv},
	eprint       = {2209.06833},
	primaryclass = {astro-ph.SR},
	adsurl       = {https://ui.adsabs.harvard.edu/abs/2023MNRAS.518.1057E}
}

@ARTICLE{El-Badry+2023:2023MNRAS.521.4323E_GaiaBH2,
       author = {{El-Badry}, Kareem and {Rix}, Hans-Walter and {Cendes}, Yvette and {Rodriguez}, Antonio C. and {Conroy}, Charlie and {Quataert}, Eliot and {Hawkins}, Keith and {Zari}, Eleonora and {Hobson}, Melissa and {Breivik}, Katelyn and {Rau}, Arne and {Berger}, Edo and {Shahaf}, Sahar and {Seeburger}, Rhys and {Burdge}, Kevin B. and {Latham}, David W. and {Buchhave}, Lars A. and {Bieryla}, Allyson and {Bashi}, Dolev and {Mazeh}, Tsevi and {Faigler}, Simchon},
        title = "{A red giant orbiting a black hole}",
      journal = {\mnras},
         year = 2023,
        month = may,
       volume = {521},
       number = {3},
        pages = {4323-4348},
          doi = {10.1093/mnras/stad799},
archivePrefix = {arXiv},
       eprint = {2302.07880},
 primaryClass = {astro-ph.SR},
       adsurl = {https://ui.adsabs.harvard.edu/abs/2023MNRAS.521.4323E}
}

@ARTICLE{GaiaCollaboration+2024:2024AA...686L...2G_GaiaBH3,
       author = {{Gaia Collaboration} and {Panuzzo}, P. and {Mazeh}, T. and {Arenou}, F. and {Holl}, B. and {Caffau}, E. and {Jorissen}, A. and {Babusiaux}, C. and {Gavras}, P. and {Sahlmann}, J. and {Bastian}, U. and {Wyrzykowski}, {\L}. and {Eyer}, L. and {Leclerc}, N. and {Bauchet}, N. and {Bombrun}, A. and {Mowlavi}, N. and {Seabroke}, G.~M. and {Teyssier}, D. and {Balbinot}, E. and {Helmi}, A. and {Brown}, A.~G.~A. and {Vallenari}, A. and {Prusti}, T. and {de Bruijne}, J.~H.~J. and {Barbier}, A. and {Biermann}, M. and {Creevey}, O.~L. and {Ducourant}, C. and {Evans}, D.~W. and {Guerra}, R. and {Hutton}, A. and {Jordi}, C. and {Klioner}, S.~A. and {Lammers}, U. and {Lindegren}, L. and {Luri}, X. and {Mignard}, F. and {Nicolas}, C. and {Randich}, S. and {Sartoretti}, P. and {Smiljanic}, R. and {Tanga}, P. and {Walton}, N.~A. and {Aerts}, C. and {Bailer-Jones}, C.~A.~L. and {Cropper}, M. and {Drimmel}, R. and {Jansen}, F. and {Katz}, D. and {Lattanzi}, M.~G. and {Soubiran}, C. and {Th{\'e}venin}, F. and {van Leeuwen}, F. and {Andrae}, R. and {Audard}, M. and {Bakker}, J. and {Blomme}, R. and {Casta{\~n}eda}, J. and {De Angeli}, F. and {Fabricius}, C. and {Fouesneau}, M. and {Fr{\'e}mat}, Y. and {Galluccio}, L. and {Guerrier}, A. and {Heiter}, U. and {Masana}, E. and {Messineo}, R. and {Nienartowicz}, K. and {Pailler}, F. and {Riclet}, F. and {Roux}, W. and {Sordo}, R. and {Gracia-Abril}, G. and {Portell}, J. and {Altmann}, M. and {Benson}, K. and {Berthier}, J. and {Burgess}, P.~W. and {Busonero}, D. and {Busso}, G. and {Cacciari}, C. and {C{\'a}novas}, H. and {Carrasco}, J.~M. and {Carry}, B. and {Cellino}, A. and {Cheek}, N. and {Clementini}, G. and {Damerdji}, Y. and {Davidson}, M. and {de Teodoro}, P. and {Delchambre}, L. and {Dell'Oro}, A. and {Fraile Garcia}, E. and {Garabato}, D. and {Garc{\'\i}a-Lario}, P. and {Haigron}, R. and {Hambly}, N.~C. and {Harrison}, D.~L. and {Hatzidimitriou}, D. and {Hern{\'a}ndez}, J. and {Hestroffer}, D. and {Hodgkin}, S.~T. and {Jamal}, S. and {Jevardat de Fombelle}, G. and {Jordan}, S. and {Krone-Martins}, A. and {Lanzafame}, A.~C. and {L{\"o}ffler}, W. and {Lorca}, A. and {Marchal}, O. and {Marrese}, P.~M. and {Moitinho}, A. and {Muinonen}, K. and {Nu{\~n}ez Campos}, M. and {Oreshina-Slezak}, I. and {Osborne}, P. and {Pancino}, E. and {Pauwels}, T. and {Recio-Blanco}, A. and {Riello}, M. and {Rimoldini}, L. and {Robin}, A.~C. and {Roegiers}, T. and {Sarro}, L.~M. and {Schultheis}, M. and {Smith}, M. and {Sozzetti}, A. and {Utrilla}, E. and {van Leeuwen}, M. and {Weingrill}, K. and {Abbas}, U. and {{\'A}brah{\'a}m}, P. and {Abreu Aramburu}, A. and {Ahmed}, S. and {Altavilla}, G. and {{\'A}lvarez}, M.~A. and {Anders}, F. and {Anderson}, R.~I. and {Anglada Varela}, E. and {Antoja}, T. and {Baig}, S. and {Baines}, D. and {Baker}, S.~G. and {Balaguer-N{\'u}{\~n}ez}, L. and {Balog}, Z. and {Barache}, C. and {Barros}, M. and {Barstow}, M.~A. and {Bartolom{\'e}}, S. and {Bashi}, D. and {Bassilana}, J.-L. and {Baudeau}, N. and {Becciani}, U. and {Bedin}, L.~R. and {Bellas-Velidis}, I. and {Bellazzini}, M. and {Beordo}, W. and {Bernet}, M. and {Bertolotto}, C. and {Bertone}, S. and {Bianchi}, L. and {Binnenfeld}, A. and {Blanco-Cuaresma}, S. and {Bland-Hawthorn}, J. and {Blazere}, A. and {Boch}, T. and {Bossini}, D. and {Bouquillon}, S. and {Bragaglia}, A. and {Braine}, J. and {Bratsolis}, E. and {Breedt}, E. and {Bressan}, A. and {Brouillet}, N. and {Brugaletta}, E. and {Bucciarelli}, B. and {Butkevich}, A.~G. and {Buzzi}, R. and {Camut}, A. and {Cancelliere}, R. and {Cantat-Gaudin}, T. and {Capilla Guilarte}, D. and {Carballo}, R. and {Carlucci}, T. and {Carnerero}, M.~I. and {Carretero}, J. and {Carton}, S. and {Casamiquela}, L. and {Casey}, A. and {Castellani}, M. and {Castro-Ginard}, A. and {Ceraj}, L. and {Cesare}, V. and {Charlot}, P. and {Chaudet}, C. and {Chemin}, L. and {Chiavassa}, A. and {Chornay}, N. and {Chosson}, D.},
        title = "{Discovery of a dormant 33 solar-mass black hole in pre-release Gaia astrometry}",
      journal = {\aap},
         year = 2024,
        month = jun,
       volume = {686},
          eid = {L2},
        pages = {L2},
          doi = {10.1051/0004-6361/202449763},
archivePrefix = {arXiv},
       eprint = {2404.10486},
 primaryClass = {astro-ph.GA},
       adsurl = {https://ui.adsabs.harvard.edu/abs/2024A&A...686L...2G}
}

@article{Breivik+2017:2017ApJ...850L..13B,
	title        = {{Revealing Black Holes with Gaia}},
	author       = {{Breivik}, Katelyn and {Chatterjee}, Sourav and {Larson}, Shane L.},
	year         = 2017,
	month        = nov,
	journal      = {\apjl},
	volume       = 850,
	number       = 1,
	pages        = {L13},
	doi          = {10.3847/2041-8213/aa97d5},
	eid          = {L13},
	archiveprefix = {arXiv},
	eprint       = {1710.04657},
	primaryclass = {astro-ph.SR},
	adsurl       = {https://ui.adsabs.harvard.edu/abs/2017ApJ...850L..13B}
}

@ARTICLE{Olejak+2020:2020A&A...638A..94O,
       author = {{Olejak}, A. and {Belczynski}, K. and {Bulik}, T. and {Sobolewska}, M.},
        title = "{Synthetic catalog of black holes in the Milky Way}",
      journal = {\aap},
         year = 2020,
        month = jun,
       volume = {638},
          eid = {A94},
        pages = {A94},
          doi = {10.1051/0004-6361/201936557},
archivePrefix = {arXiv},
       eprint = {1908.08775},
 primaryClass = {astro-ph.SR},
       adsurl = {https://ui.adsabs.harvard.edu/abs/2020A&A...638A..94O}
}

@ARTICLE{Nagarajan+2025:2025PASP..137c4203N,
       author = {{Nagarajan}, Pranav and {El-Badry}, Kareem},
        title = "{Mixed Origins: Strong Natal Kicks for Some Black Holes and None for Others}",
      journal = {\pasp},
         year = 2025,
        month = mar,
       volume = {137},
       number = {3},
          eid = {034203},
        pages = {034203},
          doi = {10.1088/1538-3873/adb6d6},
archivePrefix = {arXiv},
       eprint = {2411.16847},
 primaryClass = {astro-ph.GA},
       adsurl = {https://scixplorer.org/abs/2025PASP..137c4203N}
}

@ARTICLE{wagg_dr4_bh_all_orbits,
       author = {{Wagg}, Tom and {Price-Whelan}, Adrian and {Casey}, Andrew and {Horta} Danny},
        title = "{The Galactic orbits of the Gaia DR4 black holes}",
      journal = {},
         year = {in prep.},
}

@ARTICLE{Tajer:inprep,
       author = {{Tajer}, Haniyeh and {Behmard}, Aida and {Price-Whelan}, Adrian and {Casey}, Andrew},
        title = "{A data driven model of Gaia DR4 RVS spectra using SDSS-V abundances}",
      journal = {},
         year = {in prep.},
}

@ARTICLE{Wagg+2026:underworldI,
       author = {{Wagg}, Tom and {Breivik}, Katelyn and {Price-Whelan}, Adrian M. and {Renzo}, Mathieu and {Dalcanton}, Julianne J. and {Abrams}, Natasha S.},
        title = "{Charting the Galactic Underworld I: Comprehensive simulations of the kinematics, rates, and demographics of Milky Way black holes}",
      journal = {arXiv e-prints},
         year = 2026,
        month = jul,
          eid = {arXiv:2607.22814},
        pages = {arXiv:2607.22814},
          doi = {10.48550/arXiv.2607.22814},
archivePrefix = {arXiv},
       eprint = {2607.22814},
 primaryClass = {astro-ph.GA},
       adsurl = {https://ui.adsabs.harvard.edu/abs/2026arXiv260722814W}
}

@ARTICLE{Olejak+2026:2026ApJ..1006...13O,
       author = {{Olejak}, Aleksandra and {Klencki}, Jakub and {Gomez}, Alejandro Vigna- and {de Mink}, Selma E. and {van Son}, Lieke and {Cehula}, Jakub and {Stegmann}, Jakob and {Ryu}, Taeho and {Hendriks}, David D.},
        title = "{Nonconservative Mass Transfer as a Formation Channel for Gaia Black Hole Systems}",
      journal = {\apj},
         year = 2026,
        month = jul,
       volume = {1006},
       number = {1},
          eid = {13},
        pages = {13},
          doi = {10.3847/1538-4357/ae8097},
archivePrefix = {arXiv},
       eprint = {2511.10728},
 primaryClass = {astro-ph.HE},
       adsurl = {https://scixplorer.org/abs/2026ApJ..1006...13O}
}

@ARTICLE{Mapelli+2026:2026A&A...713A..58M,
       author = {{Mapelli}, Michela and {Sgalletta}, Cecilia and {M{\"u}ller-Horn}, Johanna and {Iorio}, Giuliano and {Rinaldi}, Stefano and {Burt}, Christian and {Mar{\'\i}n Pina}, Daniel and {Romagnolo}, Amedeo},
        title = "{The role of accretion efficiency, natal kicks, and angular momentum transport in the formation of the Gaia black holes}",
      journal = {\aap},
         year = 2026,
        month = sep,
       volume = {713},
          eid = {A58},
        pages = {A58},
          doi = {10.1051/0004-6361/202660419},
archivePrefix = {arXiv},
       eprint = {2604.12839},
 primaryClass = {astro-ph.HE},
       adsurl = {https://scixplorer.org/abs/2026A&A...713A..58M}
}

@ARTICLE{Nagarajan+2025:2025PASP..137d4202N,
       author = {{Nagarajan}, Pranav and {El-Badry}, Kareem and {Chawla}, Chirag and {Di Carlo}, Ugo Niccol{\`o} and {Breivik}, Katelyn and {Rodriguez}, Carl L. and {Agrawal}, Poojan and {Delfavero}, Vera and {Chatterjee}, Sourav},
        title = "{Realistic Predictions for Gaia Black Hole Discoveries: Comparison of Isolated Binary and Dynamical Formation Models}",
      journal = {\pasp},
         year = 2025,
        month = apr,
       volume = {137},
       number = {4},
          eid = {044202},
        pages = {044202},
          doi = {10.1088/1538-3873/adc839},
archivePrefix = {arXiv},
       eprint = {2502.03527},
 primaryClass = {astro-ph.GA},
       adsurl = {https://scixplorer.org/abs/2025PASP..137d4202N}
}

@ARTICLE{Tanikawa+2023:2023ApJ...946...79T_GaiaBH2_candidate,
       author = {{Tanikawa}, Ataru and {Hattori}, Kohei and {Kawanaka}, Norita and {Kinugawa}, Tomoya and {Shikauchi}, Minori and {Tsuna}, Daichi},
        title = "{Search for a Black Hole Binary in Gaia DR3 Astrometric Binary Stars with Spectroscopic Data}",
      journal = {\apj},
         year = 2023,
        month = apr,
       volume = {946},
       number = {2},
          eid = {79},
        pages = {79},
          doi = {10.3847/1538-4357/acbf36},
archivePrefix = {arXiv},
       eprint = {2209.05632},
 primaryClass = {astro-ph.SR},
       adsurl = {https://scixplorer.org/abs/2023ApJ...946...79T}
}

@ARTICLE{Chakrabarti+2023:2023AJ....166....6C_GaiaBH1_alt,
       author = {{Chakrabarti}, Sukanya and {Simon}, Joshua D. and {Craig}, Peter A. and {Reggiani}, Henrique and {Brandt}, Timothy D. and {Guhathakurta}, Puragra and {Dalba}, Paul A. and {Kirby}, Evan N. and {Chang}, Philip and {Hey}, Daniel R. and {Savino}, Alessandro and {Geha}, Marla and {Thompson}, Ian B.},
        title = "{A Noninteracting Galactic Black Hole Candidate in a Binary System with a Main-sequence Star}",
      journal = {\aj},
         year = 2023,
        month = jul,
       volume = {166},
       number = {1},
          eid = {6},
        pages = {6},
          doi = {10.3847/1538-3881/accf21},
archivePrefix = {arXiv},
       eprint = {2210.05003},
 primaryClass = {astro-ph.GA},
       adsurl = {https://scixplorer.org/abs/2023AJ....166....6C}
}

@ARTICLE{El-Badry+2024:2024OJAp....7E..38E_BH3_formation,
       author = {{El-Badry}, Kareem},
        title = "{On the formation of a 33 solar-mass black hole in a low-metallicity binary}",
      journal = {The Open Journal of Astrophysics},
         year = 2024,
        month = may,
       volume = {7},
          eid = {38},
        pages = {38},
          doi = {10.33232/001c.117652},
archivePrefix = {arXiv},
       eprint = {2404.13047},
 primaryClass = {astro-ph.SR},
       adsurl = {https://scixplorer.org/abs/2024OJAp....7E..38E}
}

@ARTICLE{Balbinot+2024:2024A&A...687L...3B,
       author = {{Balbinot}, E. and {Dodd}, E. and {Matsuno}, T. and {Lardo}, C. and {Helmi}, A. and {Panuzzo}, P. and {Mazeh}, T. and {Holl}, B. and {Caffau}, E. and {Jorissen}, A. and {Babusiaux}, C. and {Gavras}, P. and {Wyrzykowski}, {\L}. and {Eyer}, L. and {Leclerc}, N. and {Bombrun}, A. and {Mowlavi}, N. and {Seabroke}, G.~M. and {Cabrera-Ziri}, I. and {Callingham}, T.~M. and {Ruiz-Lara}, T. and {Starkenburg}, E.},
        title = "{The 33 M$_{☉}$ black hole Gaia BH3 is part of the disrupted ED-2 star cluster}",
      journal = {\aap},
         year = 2024,
        month = jul,
       volume = {687},
          eid = {L3},
        pages = {L3},
          doi = {10.1051/0004-6361/202450425},
archivePrefix = {arXiv},
       eprint = {2404.11604},
 primaryClass = {astro-ph.GA},
       adsurl = {https://scixplorer.org/abs/2024A&A...687L...3B}
}

@ARTICLE{MarinPina+2026:2026A&A...712A.161M,
       author = {{Mar{\'\i}n Pina}, Daniel and {Gieles}, Mark and {Rastello}, Sara and {Garcia-Diago}, Cl{\`a}udia and {Iorio}, Giuliano and {Ard{\`e}vol}, Marc},
        title = "{N-body modelling of the ED-2 stream progenitor shows Gaia BH3's formation involved dynamical interactions}",
      journal = {\aap},
         year = 2026,
        month = aug,
       volume = {712},
          eid = {A161},
        pages = {A161},
          doi = {10.1051/0004-6361/202660620},
archivePrefix = {arXiv},
       eprint = {2604.24874},
 primaryClass = {astro-ph.GA},
       adsurl = {https://scixplorer.org/abs/2026A&A...712A.161M}
}

@ARTICLE{MarinPina+2026:2026arXiv261018601M,
       author = {{Mar{\'\i}n Pina}, Daniel and {Mapelli}, Michela and {Iorio}, Giuliano and {Sgalletta}, Cecilia},
        title = "{Dynamical formation of dormant black holes: Predictions for Gaia DR4}",
      journal = {arXiv e-prints},
         year = 2026,
        month = oct,
          eid = {arXiv:2610.18601},
        pages = {arXiv:2610.18601},
          doi = {10.48550/arXiv.2610.18601},
archivePrefix = {arXiv},
       eprint = {2610.18601},
 primaryClass = {astro-ph.GA},
       adsurl = {https://scixplorer.org/abs/2026arXiv261018601M}
}

@ARTICLE{GaiaCollaboration2026_DR4_BHs,
       author = {{Gaia Collaboration} and
                 {Mazeh}, T. and {Panuzzo}, P. and {Holl}, B. and
                 {El-Badry}, K. and {Babusiaux}, C. and {Bastian}, U. and
                 {Binnenfeld}, A. and {Eyer}, L. and {Jorissen}, A. and
                 others},
        title = "{Gaia Data Release 4: Dormant black holes discovered in binaries}",
      journal = {\aap},
         year = 2026,
        month = dec,
       volume = {in press},
          doi = {10.1051/0004-6361/202662927},
          url = {https://doi.org/10.1051/0004-6361/202662927},
         note = {Forthcoming}
}

@ARTICLE{Carrillo+2024:2024MNRAS.527.2165C,
       author = {{Carrillo}, Andreia and {Deason}, Alis J. and {Fattahi}, Azadeh and {Callingham}, Thomas M. and {Grand}, Robert J.~J.},
        title = "{Can we really pick and choose? Benchmarking various selections of Gaia Enceladus/Sausage stars in observations with simulations}",
      journal = {\mnras},
         year = 2024,
        month = jan,
       volume = {527},
       number = {2},
        pages = {2165-2184},
          doi = {10.1093/mnras/stad3274},
archivePrefix = {arXiv},
       eprint = {2306.00770},
 primaryClass = {astro-ph.GA},
       adsurl = {https://scixplorer.org/abs/2024MNRAS.527.2165C}
}

@ARTICLE{Helmi+2018:2018Natur.563...85H,
       author = {{Helmi}, Amina and {Babusiaux}, Carine and {Koppelman}, Helmer H. and {Massari}, Davide and {Veljanoski}, Jovan and {Brown}, Anthony G.~A.},
        title = "{The merger that led to the formation of the Milky Way's inner stellar halo and thick disk}",
      journal = {\nat},
         year = 2018,
        month = oct,
       volume = {563},
       number = {7729},
        pages = {85-88},
          doi = {10.1038/s41586-018-0625-x},
archivePrefix = {arXiv},
       eprint = {1806.06038},
 primaryClass = {astro-ph.GA},
       adsurl = {https://scixplorer.org/abs/2018Natur.563...85H}
}

@ARTICLE{Belokurov+2018:2018MNRAS.478..611B,
       author = {{Belokurov}, V. and {Erkal}, D. and {Evans}, N.~W. and {Koposov}, S.~E. and {Deason}, A.~J.},
        title = "{Co-formation of the disc and the stellar halo}",
      journal = {\mnras},
         year = 2018,
        month = jul,
       volume = {478},
       number = {1},
        pages = {611-619},
          doi = {10.1093/mnras/sty982},
archivePrefix = {arXiv},
       eprint = {1802.03414},
 primaryClass = {astro-ph.GA},
       adsurl = {https://scixplorer.org/abs/2018MNRAS.478..611B}
}

@ARTICLE{Gallart+2019:2019NatAs...3..932G,
       author = {{Gallart}, Carme and {Bernard}, Edouard J. and {Brook}, Chris B. and {Ruiz-Lara}, Tom{\'a}s and {Cassisi}, Santi and {Hill}, Vanessa and {Monelli}, Matteo},
        title = "{Uncovering the birth of the Milky Way through accurate stellar ages with Gaia}",
      journal = {Nature Astronomy},
         year = 2019,
        month = jul,
       volume = {3},
        pages = {932-939},
          doi = {10.1038/s41550-019-0829-5},
archivePrefix = {arXiv},
       eprint = {1901.02900},
 primaryClass = {astro-ph.GA},
       adsurl = {https://scixplorer.org/abs/2019NatAs...3..932G}
}

@ARTICLE{Bonaca+2020:2020ApJ...897L..18B,
       author = {{Bonaca}, Ana and {Conroy}, Charlie and {Cargile}, Phillip A. and {Naidu}, Rohan P. and {Johnson}, Benjamin D. and {Zaritsky}, Dennis and {Ting}, Yuan-Sen and {Caldwell}, Nelson and {Han}, Jiwon Jesse and {van Dokkum}, Pieter},
        title = "{Timing the Early Assembly of the Milky Way with the H3 Survey}",
      journal = {\apjl},
         year = 2020,
        month = jul,
       volume = {897},
       number = {1},
          eid = {L18},
        pages = {L18},
          doi = {10.3847/2041-8213/ab9caa},
archivePrefix = {arXiv},
       eprint = {2004.11384},
 primaryClass = {astro-ph.GA},
       adsurl = {https://scixplorer.org/abs/2020ApJ...897L..18B}
}

@ARTICLE{Naidu+2021:2021ApJ...923...92N,
       author = {{Naidu}, Rohan P. and {Conroy}, Charlie and {Bonaca}, Ana and {Zaritsky}, Dennis and {Weinberger}, Rainer and {Ting}, Yuan-Sen and {Caldwell}, Nelson and {Tacchella}, Sandro and {Han}, Jiwon Jesse and {Speagle}, Joshua S. and {Cargile}, Phillip A.},
        title = "{Reconstructing the Last Major Merger of the Milky Way with the H3 Survey}",
      journal = {\apj},
         year = 2021,
        month = dec,
       volume = {923},
       number = {1},
          eid = {92},
        pages = {92},
          doi = {10.3847/1538-4357/ac2d2d},
archivePrefix = {arXiv},
       eprint = {2103.03251},
 primaryClass = {astro-ph.GA},
       adsurl = {https://scixplorer.org/abs/2021ApJ...923...92N}
}

@ARTICLE{Lane+2022:2022MNRAS.510.5119L,
       author = {{Lane}, James M.~M. and {Bovy}, Jo and {Mackereth}, J. Ted},
        title = "{The kinematic properties of Milky Way stellar halo populations}",
      journal = {\mnras},
         year = 2022,
        month = mar,
       volume = {510},
       number = {4},
        pages = {5119-5141},
          doi = {10.1093/mnras/stab3755},
archivePrefix = {arXiv},
       eprint = {2106.09699},
 primaryClass = {astro-ph.GA},
       adsurl = {https://scixplorer.org/abs/2022MNRAS.510.5119L}
}
